\documentclass[aps,pre,twocolumn,showpacs,superscriptaddress]{revtex4-2}
\usepackage{amsmath,amssymb,graphicx,bm}
\usepackage[usenames,dvipsnames]{xcolor}
\usepackage[colorlinks=true, urlcolor=blue, citecolor=blue, linkcolor=blue]{hyperref}
\usepackage{cleveref}
\usepackage{subcaption}
\usepackage{geometry} % For wider page margins
\usepackage{array} % For better column formatting
\usepackage{tabularx} % For flexible column widths
\usepackage{cancel}
\usepackage{ragged2e}
\DeclareCaptionJustification{justified}{\justifying}
\begin{document}

\title{Adaptive Response, Memory, and Information in a Linear Stochastic Feedback Model}

\author{Le{\"i}la Moueddene}
\affiliation{Applied Theoretical Physics-Computational Physics, Institute of Physics, University of Freiburg, 79104 Freiburg, Germany}
\author{Vincent Perez}
\affiliation{Applied Theoretical Physics-Computational Physics, Institute of Physics, University of Freiburg, 79104 Freiburg, Germany}
\author{Joachim Dzubiella}
\email{joachim.dzubiella@physik.uni-freiburg.de}
\affiliation{Applied Theoretical Physics-Computational Physics, Institute of Physics, University of Freiburg, 79104 Freiburg, Germany}
\affiliation{Cluster of Excellence livMatS @ FIT-Freiburg Center for Interactive Materials and Bioinspired Technologies, University of Freiburg, Georges-Köhler-Allee 105, 79110 Freiburg, Germany}

\begin{abstract}
Linear stochastic feedback models provide a simple setting for examining the connections between adaptive response, memory, information, and thermodynamic cost. We revisit a model consisting of an observable coupled nonreciprocally to a hidden variable, combining established results with additional analytical developments. Exact response functions characterize how negative feedback suppresses the stationary or slowly varying mean response while preserving transient responses to force changes, including a limit of perfect adaptation. Complementary generalized Langevin representations connect this behavior to memory kernels, relaxation, and effective dynamical parameters. We distinguish the dissipation required to maintain stationary feedback from the additional dissipation induced by external driving, and relate external work extraction to the occurrence of negative effective friction. Within the specified model, combined fluctuation and response measurements determine the housekeeping entropy production, while response measurements alone provide a lower bound in the negative-feedback regime. We further distinguish information flow from storage, prediction, and readout, showing how information about a previously applied force amplitude can remain hidden despite perfect adaptation and become observable during relaxation after force removal. Together, these results clarify how feedback-generated memory shapes adaptive response, fluctuations, and information retention, and which thermodynamic and informational properties can be inferred from partial observations.
\end{abstract}

\maketitle

\section{Introduction}

Feedback allows systems to regulate their response to
external perturbations. When this regulation involves internal
degrees of freedom with finite relaxation times, it also introduces
memory: the present response depends on the history of the system. Generalized Langevin equations (GLEs) provide a natural framework for
describing such effects through memory kernels and temporally
correlated noise~\cite{Kubo1966,Zwanzig2001,Mori1965,Hanggi2005}.
Eliminating internal variables makes this connection explicit,
particularly in linear systems, where coarse-graining can be
performed analytically~\cite{mass3,Netz:FDT, SCHILLING20221}.
Away from equilibrium, the resulting memory and noise need not
satisfy an equilibrium fluctuation--dissipation relation, raising
questions about the relation between response, hidden dynamics,
and dissipation~\cite{PhysRevResearch.6.013190}.
% Bibliography check: the entry Chaudhuri2010 has inconsistent
% bibliographic details. Restore \cite{Chaudhuri2010} here once
% the intended reference and its relevance have been verified.

A useful setting for these questions is a pair of linearly coupled
stochastic variables. Despite their simplicity, such models exhibit
a rich range of nonequilibrium behavior. They have been studied
extensively in the contexts of Brownian gyrators and coupled thermal
systems~\cite{PhysRevLett.99.230602,PhysRevE.98.042149,PhysRevE.97.052121}, cross-correlations and
irreversibility~\cite{PhysRevE.85.061127,Luck_2019}, and feedback
cooling~\cite{Munakata_2013,Horowitz_2014,Kumasaki2026}.
Their thermodynamic interpretation belongs to the broader framework
of stochastic thermodynamics~\cite{Seifert2012}, with continuing
developments concerning dissipation from nonreciprocal interactions
and its inference~\cite{Zhang:PRR,fsph-437v}. Related questions about
the energetic requirements of maintaining functional nonequilibrium
states also arise in biological systems~\cite{MehtaSchwab2012}.

A particularly important foundation for the present work is the
analysis of Loos and Klapp~\cite{Loos_2020, Doerries_2021}. They established explicit
connections between nonreciprocal interactions, memory generated by
hidden degrees of freedom, and heat and information flows.
Their treatment relates the full Markovian dynamics to a reduced
non-Markovian description and clarifies the thermodynamic roles of
individual subsystems. We build on this perspective, using the
two-variable model to develop a compact account centered on adaptive
response and its explicit relation to memory, inference, drive-induced dissipation, information flow and prediction, and information
storage and readout. 

In our work, \emph{adaptive response} means feedback-mediated suppression
of the stationary or slowly varying mean response to an external
force, relative to the uncoupled system, while retaining a transient
response to changes in that force. \emph{Perfect adaptation} means
that the observable returns to its preperturbation stationary mean
after a constant force is applied. This definition concerns the
mean response; regulation of the fluctuation amplitude is a separate
property~\cite{pareto}. The energetic requirements of adaptation and the trade-offs
between dissipation, accuracy, and response speed have been explored
in several settings~\cite{Adaptivity:Nature,Sensory:PLOS,pareto}. The present model provides a transparent
setting in which these questions can be examined alongside the
frequency dependence of response and the underlying memory kernel.
It also permits effective dynamical descriptions to be assessed
against the exact response, a useful consideration when reduced
descriptions involve negative friction~\cite{PeiMaes2025,negative_friction} or effective masses~\cite{mass1,mass2,mass3}.

An information-theoretic description adds a complementary
perspective~\cite{cover2006elements}. Thermodynamic information
processing~\cite{Berut2012,Parrondo:Nature, Allahverdyan_2009}, information transmission
through hidden observables~\cite{PhysRevLett.133.158401},
environmentally mediated correlations~\cite{PhysRevResearch.6.043275},
and work extraction from environmental
memory~\cite{muruga2026extractingworkhiddendegrees} illustrate
different aspects of this connection. In the present setting, it
is useful to distinguish equal-time correlations and information
flow from information about a past input, predictive information,
and information recoverable from the observed trajectory. These
quantities address different questions, even when they arise from
the same feedback dynamics.

One of our aims is to bring these established perspectives
together in a concise,  coherent, and analytically tractable example.
We extend and complement this synthesis with explicit analyses
connecting frequency-dependent response, memory,
drive-induced dissipation, and information storage
and readout.
Throughout, we distinguish properties of the full system from those
accessible through observation of a single variable. This distinction
is particularly relevant when inferring dissipation from partial observations and assessing what fluctuations and response reveal
about hidden feedback.

\section{Model and its basic properties}
\label{sec:basic_model}

We consider the coupled, linear overdamped Langevin equations
for the stochastic variables $x$ and $\phi$,
\begin{align}
    \gamma_x \dot{x}
    &= -k_x x - g\phi + f_{\rm ext} + \xi_x,
    \label{eq:x_eq}\\
    \gamma_\phi \dot{\phi}
    &= -k_\phi \phi - hx + \xi_\phi,
    \label{eq:phi_eq}
\end{align}
which we interpret mechanically. Here, $x(t)$ is an observable
position, $\phi(t)$ an internal feedback variable,
$\gamma_\alpha>0$ (with $\alpha=x,\phi$) are friction constants,
and $k_\alpha$ are spring constants. We assume $k_x>0$ throughout and $k_\phi>0$
unless explicitly considering the perfectly adapting
case $k_\phi=0$. The term $-g\phi(t)$ is
the feedback force acting on $x$, $-hx(t)$ couples the observable
to the auxiliary variable, and $f_{\rm ext}(t)$ is an externally
prescribed force. The $\xi_\alpha(t)$ are independent,
zero-mean Gaussian white noises with correlations
\begin{align}
    \langle \xi_\alpha(t)\xi_\beta(t')\rangle
    = 2\sigma_\alpha\delta_{\alpha\beta}\delta(t-t'),
    \qquad \alpha,\beta\in\{x,\phi\},
    \label{eq:noise}
\end{align}
where $\sigma_\alpha=\gamma_\alpha k_BT_\alpha$ satisfies
the fluctuation--dissipation relation for each individual bath.
We write $T\equiv T_x$ and allow $T_\phi$ to differ from $T$.
Nonequilibrium behavior can arise from nonreciprocal coupling
even when the bath temperatures are equal. In our mechanical
picture, both variables have dimensions of length and the
couplings $g$ and $h$ have dimensions of spring constants.
Other interpretations of the variables lead to the same
mathematical structure; see, for example,
Refs.~\cite{PhysRevE.85.061127, Loos_2020,pareto}. {In particular, the present model is covered by \cite{Loos_2020} for $n=1$.}

We focus primarily on negative feedback and its relation to
adaptive response and memory. The loop $x\to\phi\to x$ has coupling
product $gh$: for $gh<0$, the induced feedback opposes a
sustained displacement of $x$. For positive bare stiffnesses
and frictions, this negative feedback regime is linearly stable.
The auxiliary variable $\phi$ responds to (or 'learns' from) $x$ and feeds back
onto its dynamic evolution. When $\phi$ is unobserved, eliminating it
generates an effective memory in the reduced description
of $x$, as discussed in Sec.~\ref{sec:GLE}.
We define the useful bare relaxation rates $a_i$ 
\[
    a_x=\frac{k_x}{\gamma_x}, \qquad
    a_\phi=\frac{k_\phi}{\gamma_\phi}. 
\]

\begin{figure*}
    \centering
    % TODO FIGURE ARTWORK: replace "Marginal equilibrium" by "Variance-neutral".
    \includegraphics[width=0.9\linewidth]{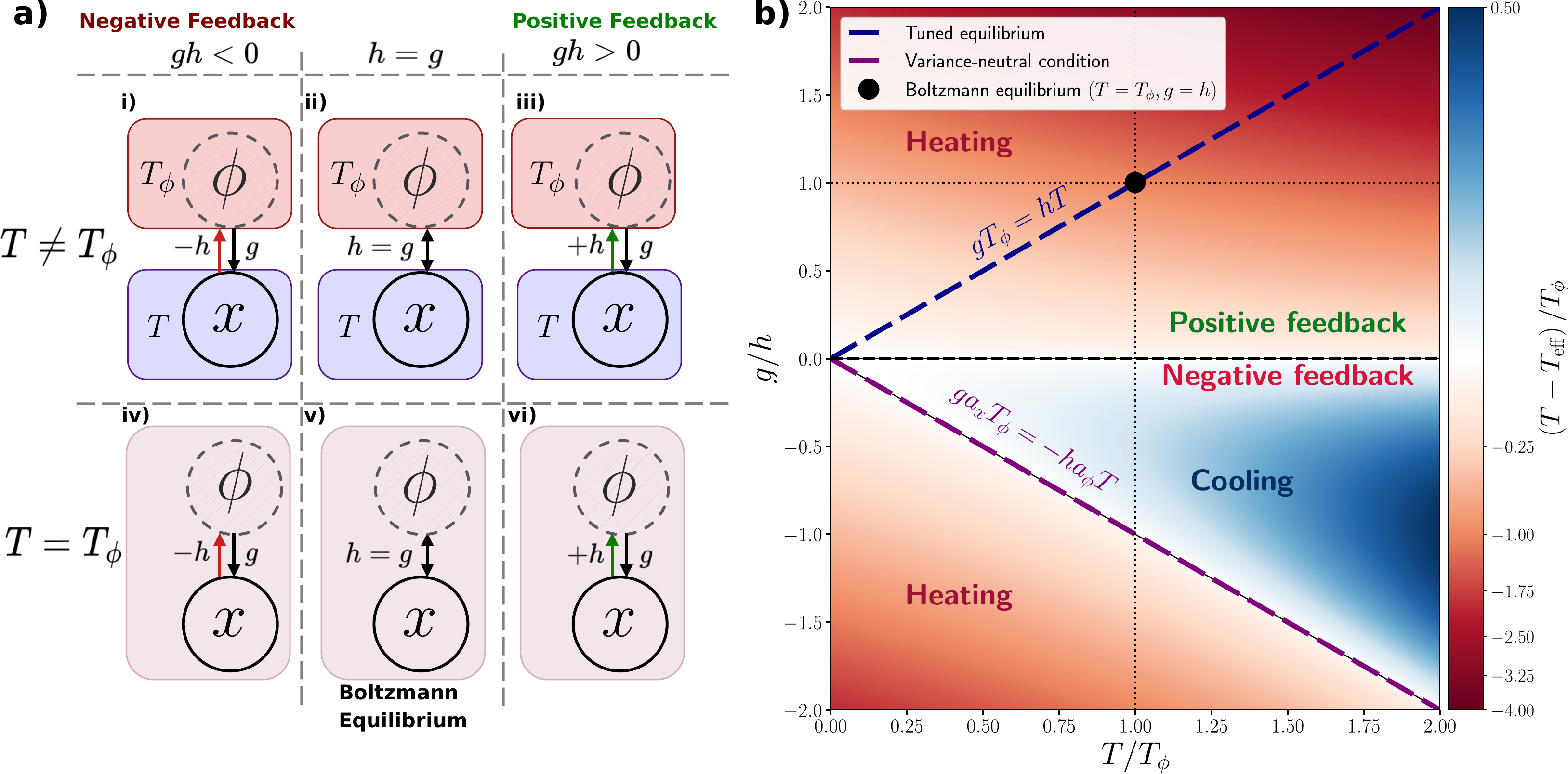}
    \caption{
    (a) Coupling regimes of
    Eqs.~(\ref{eq:x_eq})--(\ref{eq:phi_eq}).
    Cases i)--iii) illustrate negative feedback, reciprocal
    coupling, and (non)reciprocal positive feedback,
    respectively, for $T\neq T_\phi$.
    Cases iv)--vi) show the corresponding regimes for
    $T=T_\phi$.
    Reciprocal coupling ($g=h$) at equal bath temperatures
    gives Boltzmann equilibrium in the stable regime
    [case v)].
    (b) Parameter diagram in terms of $g/h$ and $T/T_\phi$.
    The blue diagonal in the positive-feedback regime
    marks the tuned-equilibrium (TE) condition
    $gT_\phi=hT$. For stable parameters, the joint
    dynamics satisfies detailed balance on this line,
    and both the visible-bath entropy flow for $x$
    and the total entropy production vanish
    (see Sec.~\ref{sec:EP} and
    App.~\ref{app:App_Detailed}).
    The solid black circle denotes the reciprocal,
    equal-temperature Boltzmann-equilibrium case.
    The variance-neutral condition
    $g a_x T_\phi=-h a_\phi T$ marks
    $T_{\rm eff}=T$, with the effective temperature $T_{\rm eff}$ (dashed diagonal line in the negative feedback regime) defined in
    Eq.~(\ref{eq:Teff}); it does not generally imply
    detailed balance.
    'Heating' and 'cooling' refer here to enhanced
    ($T_{\rm eff}>T$) and reduced ($T_{\rm eff}<T$)
    stationary variance of $x$, respectively, relative
    to the uncoupled system, $g=0$. For convenience, all other parameters are set to unity. 
    }
    \label{fig:1}
\end{figure*}

The coupling forces in
Eqs.~(\ref{eq:x_eq})--(\ref{eq:phi_eq}) derive from a common
potential only for $g=h$; otherwise, the coupling is
nonreciprocal~\cite{Loos_2020}.
For $g=h$ and $T=T_\phi$, the stable system has a
Boltzmann equilibrium distribution.
The dynamics of $x$ and $\phi$ become fully uncoupled
for $g=h=0$. For $g=0$, $x$ evolves independently of
$\phi$ and, under a constant external force, has the
Boltzmann distribution of a harmonically confined
variable at temperature $T$.

Figure~\ref{fig:1}(a) illustrates six coupling and
temperature regimes. Our principal focus is on
cases i) and iv), where $gh<0$.
For completeness, Fig.~\ref{fig:1}(b) also shows the
tuned-equilibrium (TE) condition \cite{Loos_2020}
\[
    gT_\phi=hT, 
\]
only found in the positive feedback regime. For stable parameters, this condition yields vanishing
stationary probability currents and detailed balance
for the joint stochastic dynamics under a constant
external force
\cite{Thouless:PNAS,PhysRevE.85.061127,Loos_2020,Zhang:PRR}.
It includes the reciprocal, equal-temperature case,
but can also hold for nonreciprocal coupling at unequal
bath temperatures. The corresponding
fluctuation--dissipation relations are discussed in
App.~\ref{app:App_Detailed}. Interestingly, while the TE condition ensures both the validity of the fluctuation-dissipation relation (FDR) and detailed balance, introducing a second auxiliary variable can lead to situations in which the FDR is satisfied even though detailed balance is violated \cite{Doerries_2021}.

To characterize the feedback strength independently of
the bare stiffness scales, we introduce the dimensionless
loop gain 
\begin{equation}
    \kappa\equiv\frac{gh}{k_xk_\phi},
\end{equation}
such that $\kappa<0$ corresponds to negative feedback. The gain $\kappa$ is defined
only for $k_\phi>0$; stability at $k_\phi=0$
instead requires $gh<0$, as established
in the following section.

The model defines a two-dimensional Ornstein--Uhlenbeck
process~\cite{VanKampen1992,pareto}.
Gaussian initial distributions remain Gaussian.
In the stable regime, the stationary distribution under
a constant external force is Gaussian and fully specified
by its mean and covariance matrix
(App.~\ref{app:Covariances}).

\section{Stability, relaxation, and stationary fluctuations}
\label{sec:stability}
\subsection{Stability condition}

We first consider the unforced system, $f_{\rm ext}=0$.
A constant external force shifts the stationary mean but
does not change the stability or relaxation rates.
Writing $\mathbf z=(x,\phi)^\top$, the mean obeys
\begin{equation}
    \frac{d}{dt}\langle\mathbf z\rangle
    =A\langle\mathbf z\rangle,
    \qquad
    A=
    \begin{pmatrix}
        -a_x & -g/\gamma_x\\
        -h/\gamma_\phi & -a_\phi
    \end{pmatrix},
\end{equation}
with $A$ being the drift matrix. The origin is asymptotically stable if
\begin{equation}
    \operatorname{Tr}A<0,
    \qquad
    \det A>0.
\end{equation}
The first condition is automatically satisfied for
positive bare stiffnesses and frictions, while the
second gives
\begin{equation}
    \kappa<1.
    \label{eq:stability_condition}
\end{equation}
Hence, negative feedback ($gh<0$) guarantees stability
under these assumptions.

The eigenvalues of the drift matrix are
\begin{equation}
    \lambda_\pm
    =-\frac{a_x+a_\phi}{2}
    \pm\frac{\sqrt{\Delta}}{2},
    \qquad
    \Delta=(a_x-a_\phi)^2
    +\frac{4gh}{\gamma_x\gamma_\phi}.
\end{equation}
The discriminant $\Delta$ distinguishes nonoscillatory
from damped oscillatory relaxation.
For $\Delta>0$, the eigenvalues are real and distinct,
and relaxation is a superposition of two decaying
exponentials. Individual coordinates need not relax
monotonically, since the two modes can contribute with
opposite signs.
At $\Delta=0$, the eigenvalues coincide and relaxation
can contain terms proportional to $t e^{\lambda t}$.
For $\Delta<0$, the eigenvalues form a complex-conjugate
pair, giving damped oscillations with frequency
\begin{equation}
    \omega_{\rm osc}=\frac{\sqrt{-\Delta}}{2}
\end{equation}
and exponential decay rate $(a_x+a_\phi)/2$.

Negative feedback lowers $\Delta$ and can therefore
induce damped oscillatory relaxation despite the
overdamped dynamics of each individual variable.
For reciprocal coupling, $g=h$, one instead has
$gh=g^2\geq0$ and therefore $\Delta\geq0$.
Within this overdamped two-variable model, damped
oscillatory relaxation is thus a signature of
nonreciprocity.

\subsection{Correlation time versus memory time}

The same eigenvalues also govern the decay of stationary
fluctuations. For the Ornstein--Uhlenbeck process,
the stationary connected correlation matrix satisfies
\begin{equation}
    \mathbf C(t)
    =\langle\delta\mathbf z(t)
    \delta\mathbf z(0)^\top\rangle_{\rm s}
    =e^{At}\Sigma,
    \qquad t\geq0,
\end{equation}
where
$\delta\mathbf z(t)=\mathbf z(t)-\langle\mathbf z\rangle_{\rm s}$
and
$\Sigma=\langle\delta\mathbf z\,\delta\mathbf z^\top\rangle_{\rm s}$
is the stationary covariance matrix
(App.~\ref{app:Covariances}).
Thus, the relaxation modes of the mean also appear
in the stationary time correlations.

We define the characteristic correlation time through
the slowest exponential decay rate of the joint dynamics,
\begin{equation}
    \tau_c^{-1}
    \equiv-\max\{\operatorname{Re}\lambda_+,
                    \operatorname{Re}\lambda_-\}.
\end{equation}
This gives
\begin{equation}
    \tau_c=
    \begin{cases}
        \displaystyle
        \frac{2}{a_x+a_\phi-\sqrt{\Delta}},
        & \Delta\geq0,\\[3mm]
        \displaystyle
        \frac{2}{a_x+a_\phi},
        & \Delta<0.
    \end{cases}
    \label{eq:tau_correl}
\end{equation}
In the stable regime, $\tau_c$ is positive and characterizes
the slowest exponential relaxation scale of the coupled
system as well as the observable's response. In the oscillatory regime, it is the decay time of the correlation envelope. 

It is useful to compare $\tau_c$ with the 'memory time'
\begin{equation}
    \tau_m=a_\phi^{-1},
\end{equation}
that is, the bare relaxation time of the auxiliary variable.
As shown in Sec.~\ref{sec:GLE}, $\tau_m$ sets the decay
time of the memory kernel obtained by eliminating
$\phi$. By contrast, $\tau_c$ depends on the coupled
dynamics.

At fixed bare rates, increasing the negative-feedback
strength $|gh|$ reduces the slowest relaxation time
until $\Delta=0$. In the oscillatory regime, the decay
time remains $2/(a_x+a_\phi)$, while the oscillation
frequency increases with coupling strength.
Consequently, for strong negative feedback ($\Delta < 0$) the ratio between correlation time and memory time is
\begin{equation}
    \frac{\tau_c}{\tau_m}
    =\frac{2a_\phi}{a_x+a_\phi},
    \qquad \Delta<0.
\end{equation}
A separation $\tau_c\ll\tau_m$ therefore requires
$a_x\gg a_\phi$, together with sufficiently strong
negative feedback. In this case, the reduced memory
kernel persists substantially longer than the
correlation envelope of the coupled system. Feedback can therefore make the observable relax faster
than the kernel decays.

\subsection{Stationary fluctuations and variance-based
effective temperature}

The drift eigenvalues determine the decay rates,
whereas the stationary fluctuation amplitudes also
depend on the noise strengths.
To characterize the stationary fluctuations of $x$,
we define the variance-based effective temperature
\begin{equation}
    k_BT_{\rm eff}\equiv k_x C_{xx},
    \qquad
    C_{xx}=\langle x^2\rangle_{\rm s},
\end{equation}
where the mean vanishes in the unforced system.
This definition relates the measured variance to
the bare stiffness~\cite{PhysRevE.98.042149,T_eff_2}.
The stationary marginal distribution is
\begin{equation}
    P_{\rm s}(x)
    =\sqrt{\frac{k_x}{2\pi k_BT_{\rm eff}}}
    \exp\left(-\frac{k_xx^2}{2k_BT_{\rm eff}}\right).
\end{equation}
Thus, $T_{\rm eff}$ characterizes the equal-time
fluctuations of $x$, but is not generally a
thermodynamic temperature.

For $g=0$, the observable equilibrates with its
local bath and has variance
\begin{equation}
    C_{xx}^{(0)}=\frac{k_BT}{k_x},
    \qquad
    k_BT=\frac{\sigma_x}{\gamma_x}.
\end{equation}
For the coupled system, the stationary Lyapunov
equation gives (App.~\ref{app:Covariances})
\begin{equation}
\begin{aligned}
    T_{\rm eff}&=T+\frac{g\Delta_{\rm ad}}
    {k_B k_\phi k_{\rm eff}(k_x\gamma_\phi+k_\phi\gamma_x)},\\
    \Delta_{\rm ad}&=gk_x\sigma_\phi+hk_\phi\sigma_x,
\end{aligned}
\label{eq:Teff}
\end{equation}
where
\begin{equation}
    k_{\rm eff}
    \equiv k_x-\frac{gh}{k_\phi}
    \label{eq:keff}
\end{equation}
is the effective static stiffness.
It follows by eliminating the stationary mean of
the auxiliary variable,
$\langle\phi\rangle=-(h/k_\phi)\langle x\rangle$.
Negative feedback therefore increases the static
stiffness. Its relation to the GLE and susceptibility
is discussed in the following section. In the stable regime, the denominator in
Eq.~(\ref{eq:Teff}) is positive. %The deviation from
%the reference temperature $T$ is therefore governed by
%\begin{equation}
%    g\Delta_{\rm ad}
%    =g^2k_x\sigma_\phi+gh\,k_\phi\sigma_x.
%\end{equation}
The deviation from the reference temperature $T$ is
therefore governed by
$g\Delta_{\rm ad}=g^2k_x\sigma_\phi+ghk_\phi\sigma_x$.
The first term is nonnegative and represents the
transmission of auxiliary-variable noise to $x$.
For negative feedback, the second term is negative
and represents the suppression of fluctuations
generated by the local bath.
Their competition determines whether the stationary
variance is enhanced ($T_{\rm eff}>T$) or reduced
($T_{\rm eff}<T$) relative to the uncoupled reference.
We refer to these cases as configurational {\it heating}
and {\it cooling}, respectively. These terms describe the
variance and do not, by themselves, determine the
direction of heat flow.

For $g\neq0$, the two contributions cancel under
the variance-neutral condition
\begin{equation}
    \Delta_{\rm ad}=0,
    \qquad
    gk_x\sigma_\phi=-hk_\phi\sigma_x.
    \label{eq:variance_adaptation_condition}
\end{equation}
Using $\sigma_\alpha=\gamma_\alpha k_BT_\alpha$
and $a_\alpha=k_\alpha/\gamma_\alpha$, this becomes
\begin{equation}
    g\frac{a_x}{a_\phi}
    =-h\frac{T}{T_\phi},
    \label{eq:variance_adaptation_rates}
\end{equation}
and implies
\begin{equation}
    T_{\rm eff}=T,
    \qquad
    C_{xx}=C_{xx}^{(0)}=\frac{k_BT}{k_x}.
\end{equation}
For positive noise intensities, this nontrivial
condition requires $gh<0$, as illustrated in
Fig.~\ref{fig:1}(b).
The case $g=0$ trivially yields the same reference
variance. The equivalent condition was derived recently in the cellular-thermostat
model of Ref.~\cite{pareto}, where it specifies the target
stationary state for adaptation of the variance.
Here we call it \emph{variance neutrality} to distinguish
this stationary property from the adaptive mean response
to an external force studied below.

On the variance-neutral line, the stationary marginal
of $x$ coincides with that of the uncoupled equilibrium
oscillator, even though the joint dynamics remains
out of equilibrium.
Matching this marginal distribution does not establish
equilibrium fluctuation--dissipation relations or
vanishing entropy production.
The relation between stationary variance and
dissipation is examined in Sec.~\ref{sec:var}.

\section{Generalized Langevin description}
\label{sec:GLE}

Eliminating the auxiliary variable $\phi$ gives an exact
reduced equation for $x$, in which the feedback appears
as a memory kernel accompanied by colored noise.
We first derive a position-memory representation with an elastic kernel and
then rewrite it in terms of a memory friction kernel.

\subsection{Position-form GLE and colored noise}
\label{sec:GLE_Kernels}

For $k_\phi>0$, stable dynamics, and after preparation
transients have decayed, formal integration of
Eq.~(\ref{eq:phi_eq}) from the remote past gives
\begin{equation}
\begin{aligned}
    \phi(t)&=-\frac{h}{\gamma_\phi}\int_{-\infty}^{t}
    e^{-a_\phi(t-s)}x(s)\,{\rm d}s\\
    &\quad+\frac{1}{\gamma_\phi}\int_{-\infty}^{t}
    e^{-a_\phi(t-s)}\xi_\phi(s)\,{\rm d}s.
\end{aligned}
\label{eq:phi_formal}
\end{equation}
This representation also applies under time-dependent
driving. For preparation at a finite time $t_0$, the
integrals start at $t_0$ and an additional term
$e^{-a_\phi(t-t_0)}\phi(t_0)$ must be retained.

Substitution into Eq.~(\ref{eq:x_eq}) yields the
position-form GLE,
\begin{equation}
    \gamma_x\dot{x}(t)+k_xx(t)
    +\int_{-\infty}^{t}
    K_x(t-s)x(s)\,{\rm d}s
    =f_{\rm ext}(t)+\xi_{\rm eff}(t),
    \label{eq:x_GLE}
\end{equation}
with the causal position-memory (elastic) kernel
\begin{equation}
    K_x(t)
    =-\frac{gh}{\gamma_\phi}
    e^{-a_\phi t}\Theta(t)
    \label{eq:K_time}
\end{equation}
and effective noise
\begin{equation}
    \xi_{\rm eff}(t)=\xi_x(t)-\zeta(t),
    \qquad
    \zeta(t)=\frac{g}{\gamma_\phi}
    \int_{-\infty}^{t}
    e^{-a_\phi(t-s)}\xi_\phi(s)\,{\rm d}s.
    \label{eq:effnoise}
\end{equation}
The memory time and integrated kernel are
\begin{equation}
    \tau_m=a_\phi^{-1}=\frac{\gamma_\phi}{k_\phi},
    \qquad
    \int_0^\infty K_x(t)\,{\rm d}t
    =-\frac{gh}{k_\phi}
    =-\kappa k_x.
    \label{eq:kernel_measures}
\end{equation}
Thus, $\tau_m$ sets the exponential weighting of past
values of $x$, while the integrated kernel measures
the static feedback strength.
For negative feedback, $K_x(t)>0$, so the memory force
opposes slowly varying displacements of $x$.

Since the microscopic noises are independent,
the effective-noise covariance is
\begin{equation}
    \langle\xi_{\rm eff}(t)\xi_{\rm eff}(t')\rangle
    =2\sigma_x\delta(t-t')
    +\frac{g^2\sigma_\phi}{\gamma_\phi k_\phi}
    e^{-a_\phi|t-t'|}.
    \label{eq:eta_corr}
\end{equation}
The same hidden relaxation time therefore controls
both the feedback kernel and the colored-noise
correlation, although their amplitudes depend on
different combinations of parameters.

We use the Fourier convention
$x(\omega)=\int_{-\infty}^{\infty}
x(t)e^{-i\omega t}\,{\rm d}t$.
The colored contribution has the two-sided spectrum
\begin{equation}
    S_{\zeta\zeta}(\omega)
    =\frac{2g^2\sigma_\phi}
    {k_\phi^2+\omega^2\gamma_\phi^2},
    \label{eq:zeta_spectrum}
\end{equation}
while the transformed memory kernel is
\begin{equation}
    K_x(\omega)
    =-\frac{gh}{k_\phi+i\omega\gamma_\phi}.
    \label{eq:K_frequency}
\end{equation}
Its zero-frequency value determines the static
feedback. For $|\omega|\gg a_\phi$, the kernel
decreases in magnitude because the auxiliary
variable cannot follow rapid variations of $x$.

\subsection{Velocity-form GLE and memory friction}
\label{sec:velocity_GLE}

To separate static and dynamical feedback, we write
\begin{equation}
    K_x(\omega)
    =K_x(\omega=0)+i\omega{\Gamma}_x(\omega),
    \qquad
    K_x(\omega=0)=-\frac{gh}{k_\phi}.
    \label{eq:kernel_decomposition}
\end{equation}
The resulting velocity-memory kernel is
\begin{equation}
    {\Gamma}_x(\omega)
    =\frac{gh}{k_\phi(a_\phi+i\omega)},
    \qquad
    \Gamma_x(t)
    =\frac{gh}{k_\phi}e^{-a_\phi t}\Theta(t).
    \label{eq:frictionkernel}
\end{equation}
Absorbing the static contribution into the stiffness
defined in Eq.~(\ref{eq:keff}),
\begin{equation}
    k_{\rm eff}
    =k_x+K_x(\omega=0)
    =k_x-\frac{gh}{k_\phi}
    =k_x(1-\kappa),
    \label{eq:keff_GLE}
\end{equation}
gives the equivalent velocity-form GLE,
\begin{multline}
    \gamma_x\dot{x}(t)
    +\int_{-\infty}^{t}
    \Gamma_x(t-s)\dot{x}(s)\,{\rm d}s
    \\
    =-k_{\rm eff}x(t)
    +f_{\rm ext}(t)+\xi_{\rm eff}(t).
    \label{eq:v_gle}
\end{multline}
The effective noise is unchanged by this rewriting.

The position form combines the static and dynamical
effects of feedback, whereas the velocity form
separates the static restoring force from memory
friction. For negative feedback, $K_x(t)>0$ but
$\Gamma_x(t)<0$. A negative memory-friction
contribution does not by itself imply instability:
stability is determined by the full coupled dynamics, cf.~Sec.~\ref{sec:stability}. 
Indeed, both representations give
\begin{equation}
    \chi_{xx}^{-1}(\omega)
    =k_x+i\omega\gamma_x+K_x(\omega)
    =k_{\rm eff}
    +i\omega\bigl[\gamma_x+{\Gamma}_x(\omega)\bigr].
    \label{eq:chi_kernel_bridge}
\end{equation}
This identity connects the reduced memory description
to the response analysis below.
For $k_\phi>0$, the integrated memory friction gives
the total low-frequency friction,
\begin{equation}
    \gamma_{\rm eff}
    =\gamma_x+\int_0^\infty\Gamma_x(t)\,{\rm d}t
    =\gamma_x+\frac{gh\gamma_\phi}{k_\phi^2}.
    \label{eq:gamma_eff}
\end{equation}
While the memory contribution is negative for any
$gh<0$, the total effective (long-time) friction becomes negative
only when $gh<-\gamma_xk_\phi^2/\gamma_\phi$.
This is compatible with stable coupled dynamics:
$\gamma_{\rm eff}$ characterizes the low-frequency
response, not the stability of a standalone
Markovian approximation (cf. Sec.~ \ref{sec:stability}). Negative effective friction has also been reported for
probes in nonequilibrium media~\cite{PeiMaes2025}
and for molecular vibrations coupled to nonequilibrium
electrons
~\cite{negative_friction}. The connection between negative effective friction and work
extraction under periodic driving is discussed in
Sec.~\ref{sec:injected_power}. Finally, while the studied system gives rise to one simple exponential kernel, adding a second auxilliary variable leads already to a complex non-monotonic kernel that can oscillate \cite{Doerries_2021, Loos_2020}.
%The limit $k_\phi\to0$ is singular in the velocity-form
%decomposition: the separate static stiffness and
%memory-friction terms diverge.
%This limit must therefore be taken in the full
%response or treated directly in the coupled equations.

%Finally, we note that a short memory does not define a unique
%Markovian limit. At fixed bath temperatures and
%couplings, taking $\gamma_\phi\to0$ at fixed $k_\phi$
%gives $\tau_m\to0$ while retaining the integrated
%kernel $-gh/k_\phi$.
%The colored-noise spectrum tends to zero because
%$\sigma_\phi=\gamma_\phi k_BT_\phi$, and the limiting
%dynamics is
%\begin{equation}
%    \gamma_x\dot{x}
%    =-k_{\rm eff}x+f_{\rm ext}+\xi_x.
%\end{equation}
%By contrast, taking $k_\phi\to\infty$ at fixed
%$\gamma_\phi$ makes both the integrated kernel and
%the colored-noise spectrum vanish, recovering the
%bare dynamics of $x$.
%The limiting process thus depends on the scaling
%of both the memory kernel and the effective noise.

\section{Adaptive response behavior}
\label{sec:Adaptive_Response}

We use the wording 'adaptive response' to denote feedback-mediated
suppression of the stationary or slowly varying mean
response to an external force, relative to the uncoupled
system. The observable
nevertheless responds transiently when the force changes,
before the feedback counteracts the induced displacement. Perfect adaptation on the level of the mean observable means that the observable returns to its preperturbation stationary mean after a
constant force is applied. 

\subsection{Exact susceptibilities}

To characterize the full linear response, we formally
introduce a probe force $f_\phi$ acting on $\phi$, in
addition to $f_{\rm ext}$ acting on $x$.
The mean response is
\begin{equation}
    \begin{pmatrix}
        \langle x(\omega)\rangle\\
        \langle\phi(\omega)\rangle
    \end{pmatrix}
    =
    \boldsymbol{\chi}(\omega)
    \begin{pmatrix}
        f_{\rm ext}(\omega)\\
        f_\phi(\omega)
    \end{pmatrix}.
\end{equation}
Using the Fourier convention of Sec.~\ref{sec:GLE}
and defining
\begin{equation}
    \mathcal D(\omega)
    =(k_x+i\omega\gamma_x)
     (k_\phi+i\omega\gamma_\phi)-gh,
\end{equation}
the susceptibilities are
\begin{align}
    \chi_{xx}(\omega)
    &=\frac{k_\phi+i\omega\gamma_\phi}
            {\mathcal D(\omega)},
    \label{eq:chi_xx}\\
    \chi_{\phi\phi}(\omega)
    &=\frac{k_x+i\omega\gamma_x}
            {\mathcal D(\omega)},
    \label{eq:chi_pp}\\
    \chi_{x\phi}(\omega)
    &=-\frac{g}{\mathcal D(\omega)},
    \label{eq:chi_xp}\\
    \chi_{\phi x}(\omega)
    &=-\frac{h}{\mathcal D(\omega)}.
    \label{eq:chi_px}
\end{align}
The cross responses reflect the coupling asymmetry;
their temperature-weighted symmetry under detailed
balance is discussed in App.~\ref{app:App_Detailed}.
For forcing of $x$ alone, the (inverse) observable susceptibility
can equivalently be written as in Eq.~(\ref{eq:chi_kernel_bridge}). 
% \begin{equation}
%     \chi_{xx}(\omega)
%     =\frac{1}{k_x+i\omega\gamma_x+K_x(\omega)},
%     \label{eq:chi_xx2}
% \end{equation}
% as established in Sec.~\ref{sec:GLE}.
Thus, the memory kernel encodes the complete feedback
contribution to the mean response. Related explicit expressions for the memory kernel,
response, and fluctuation spectrum were derived by
Netz~\cite{Netz:FDT} for a harmonically coupled model
with nonequilibrium noise, and for the reciprocal-coupling model studied by Crisanti et al.~\cite{PhysRevE.85.061127}.

\subsection{Static adaptation and frequency-dependent response}
\label{sec:response_regimes}

\begin{figure*}
    \centering
    \includegraphics[width=\linewidth]
    {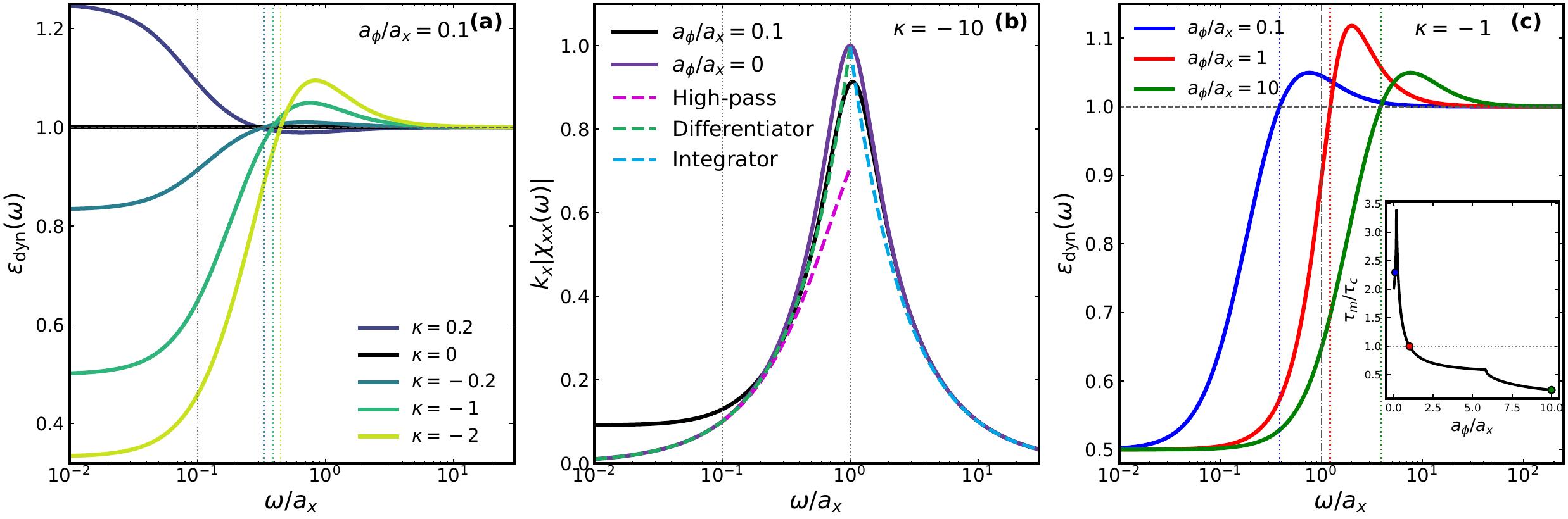}
    % TODO FIGURE ARTWORK: restrict eta=-10 to the finite-k_phi curve
    % and remove the sharp background divisions between asymptotic limits.
\caption{
    Adaptive response and frequency selectivity.
    \textbf{(a)}
    Residual-response ratio
    $\epsilon_{\rm dyn}=|\chi_{xx}|/|\chi_{\rm bare}|$
    for the indicated loop gains $\kappa$ at
    $a_\phi/a_x=0.1$ ($k_\phi=0.1$).
    The horizontal dashed line marks the bare response,
    while the vertical dotted lines indicate the crossing
    frequencies $\omega_\times$.
    \textbf{(b)}
    Normalized absolute susceptibility
    $k_x|\chi_{xx}|$, comparing
    $a_\phi/a_x=0.1$ (black) with perfect adaptation,
    $a_\phi/a_x=0$ ($k_\phi=0$; purple).
    The finite-$k_\phi$ curve has $\kappa=-10$.
    The same coupling strength is used for the
    perfect-adaptation case, for which
    $-gh/(\gamma_x\gamma_\phi a_x^2)=1$.
    Dashed curves show the reduced high-pass
    approximation [Eq.~(\ref{eq:highpass_approx}),
    magenta], differentiator limit
    [Eq.~(\ref{eq:differentiator_response}), green],
    and integrator limit
    [Eq.~(\ref{eq:integrator_response}), cyan].
    \textbf{(c)}
    Residual-response ratio at fixed $\kappa=-1$
    for the indicated bare rate ratios.
    Inset: corresponding ratio of the intrinsic
    memory time to the spectral relaxation time,
    $\tau_m/\tau_c$, with colored symbols identifying
    the main-panel curves.
}
\label{fig:regimes}
\end{figure*}

We quantify response suppression relative to the
uncoupled ('bare') system through
\begin{equation}
    \epsilon_{\rm dyn}(\omega)
    \equiv
    \frac{|\chi_{xx}(\omega)|}
         {|\chi_{\rm bare}(\omega)|},
    \qquad
    \chi_{\rm bare}(\omega)
    =\frac{1}{k_x+i\omega\gamma_x}.
    \label{eq:dynamic_adaptation_error}
\end{equation}
We refer to $\epsilon_{\rm dyn}$ as the
frequency-resolved residual response.
Values below unity indicate suppression, i.e., adaptive response, and values
above unity indicate amplification relative to the
bare system. Figure~\ref{fig:regimes}(a) illustrates how this response depends on the feedback strength $\kappa$. It reveals that feedback can suppress slow perturbations while amplifying the response at intermediate frequencies, before the coupled and bare responses converge at high frequencies.

For $k_\phi>0$, the static response is
\begin{equation}
    \chi_{xx}(0)=\frac{1}{k_{\rm eff}},
    \qquad
    \epsilon_{\rm dyn}(0)=\frac{1}{1-\kappa}.
    \label{eq:static_adaptation_error}
\end{equation}
Negative feedback therefore produces partial static adaptation, with stronger loop gain reducing the residual response, as shown in Fig.~\ref{fig:regimes}(a). Positive feedback, in contrast, enhances the static response. For negative feedback, the residual response crosses unity at the frequency 
\begin{equation}
\omega_\times^2
=a_xa_\phi+\frac{|gh|}{2\gamma_x\gamma_\phi}.
\label{eq:response_crossover}
\end{equation}
Thus, perturbations below $\omega_\times$ are suppressed relative to the bare system, whereas those above it are amplified. At high frequencies, the coupled response approaches the bare one, $\epsilon_{\rm dyn}\to1$. As illustrated in Fig.~\ref{fig:regimes}(a), static suppression can therefore coexist with finite-frequency amplification.

To further characterize this frequency dependence, we consider the absolute susceptibility $|\chi_{xx}(\omega)|$, shown in Figure \ref{fig:regimes}(b). Unlike the residual-response ratio, its maximum need not occur at a finite frequency. For negative feedback, a finite-frequency maximum occurs at
\begin{equation}
\omega_*^2
=-a_\phi^2
+\frac{
\sqrt{gh\left[
gh-2\gamma_x\gamma_\phi
a_\phi(a_\phi+a_x)
\right]}}
{\gamma_x\gamma_\phi},
\label{eq:omega_star}
\end{equation}
provided the right-hand side is positive. For $k_\phi>0$, writing $\rho=a_x/a_\phi$, this condition becomes
\begin{equation}
\kappa<\kappa_-,
\qquad
\kappa_-\equiv
\frac{1+\rho-\sqrt{(1+\rho)^2+1}}{\rho}.
\label{{eq:lowpass_condition}}
\end{equation}
For $\kappa_-<\kappa<0$, the absolute response decreases monotonically with frequency; for $\kappa<\kappa_-$, it first increases and then decreases, producing a finite-frequency peak. This criterion differs from the threshold for damped oscillatory relaxation discussed in Sec.~\ref{sec:stability}.

A particularly instructive limit is $k_\phi=0$, where the static susceptibility vanishes exactly. The corresponding response is
\begin{equation}
\chi_{xx}(\omega)
=\frac{i\omega\gamma_\phi}
{-gh+i\omega k_x\gamma_\phi
-\omega^2\gamma_x\gamma_\phi},
\qquad k_\phi=0.
\label{{eq:perfect_adaptation_response}}
\end{equation}
As shown in Fig.~\ref{fig:regimes}(b), this perfectly adapting system has no static response, while it retains a finite-frequency response maximum. After applying a constant force $F$, the stationary means are
\begin{equation}
\langle x\rangle_{\rm s}=0,
\qquad
\langle\phi\rangle_{\rm s}=\frac{F}{g}.
\end{equation}
The observable $x$ therefore loses its static dependence on the force, while the hidden variable has retained it.

In the limit $a_\phi\ll a_x$, the response also admits useful signal-processing approximations. For $a_\phi\ll|\omega|\ll a_x$, it takes the reduced high-pass form
\begin{equation}
\chi_{xx}(\omega)
\simeq
\frac{i\omega\gamma_\phi}
{-gh+i\omega k_x\gamma_\phi}.
 \label{eq:highpass_approx}
\end{equation}
Within the more restrictive window
\begin{equation}
a_\phi\ll|\omega|\ll
\min\left(
a_x,\frac{|gh|}{\gamma_\phi k_x}
\right),
\end{equation}
the response is approximately differentiating,
\begin{equation}
\chi_{xx}(\omega)
\simeq\frac{i\omega\gamma_\phi}{|gh|}.
 \label{eq:differentiator_response}
\end{equation}
At $k_\phi=0$, this differentiator behavior extends to arbitrarily low frequencies. Conversely, at high frequencies, the response is integrating, 
\begin{equation}
\chi_{xx}(\omega)
\simeq\frac{1}{i\omega\gamma_x},
\label{eq:integrator_response}
\end{equation}
independently of feedback. These asymptotic limits are also illustrated in Fig.~\ref{fig:regimes}(b).

Finally, we examine how the relative relaxation rates affect the frequency-dependent response. The role of the relative relaxation rates (memory time versus full relaxation time) is illustrated in Fig.~\ref{fig:regimes}(c), where $\epsilon_{\rm dyn}(\omega)$ is shown at fixed loop gain $\kappa=-1$ for different values of $a_\phi/a_x$. All curves share the same static response, $\epsilon_{\rm dyn}(0)=1/2$, but exhibit markedly different frequency dependences. Increasing $a_\phi/a_x$ (shorter memory times) shifts the crossover to relative amplification towards higher frequencies, thereby changing the frequency range over which the response is suppressed. The inset shows the corresponding, nonmonotonic
dependence of $\tau_m/\tau_c$ on $a_\phi/a_x$. Thus, the frequency dependence of adaptation is not determined by the loop gain alone, but also reflects the relative timescales of the coupled degrees of freedom.

\subsection{Effective oscillator interpretation - weak memory expansion}
\label{sec:Oscill_Mapping}

For $k_\phi>0$ and $|\omega|\ll a_\phi$, the memory kernel
can be expanded in powers of frequency:
\begin{equation}
    K_x(\omega)
    =-\frac{gh}{k_\phi}
    \left[
        1-i\omega\tau_m-\omega^2\tau_m^2
        +\mathcal O\bigl((\omega\tau_m)^3\bigr)
    \right],
\end{equation}
To second order in frequency, the susceptibility becomes
\begin{equation}
    \chi_{xx}(\omega)
    \simeq
    \frac{1}
    {k_{\rm eff}+i\omega\gamma_{\rm eff}
                  -\omega^2m_{\rm eff}},
    \label{eq:UD_map_simple}
\end{equation}
where $k_{\rm eff}$ and $\gamma_{\rm eff}$ are defined in
Sec.~\ref{sec:velocity_GLE}, and
\begin{equation}
    m_{\rm eff}
    =-\frac{gh\gamma_\phi^2}{k_\phi^3}.
    \label{eq:m_eff}
\end{equation}
This expansion identifies an effective mass generated by the
finite response time of the auxiliary variable, even though
the underlying dynamics is overdamped. Its sign is set by the
feedback coupling: $m_{\rm eff}>0$ for negative feedback
($gh<0$), whereas $m_{\rm eff}<0$ for positive feedback
($gh>0$). These coefficients characterize a only a low-frequency expansion, and treating the truncated expansion as an independent
dynamical equation can introduce spurious unstable modes.  Effective-mass descriptions of non-Markovian dynamics have
been discussed in Refs.~\cite{mass1,mass2,mass3}. The expansion
can also be extended to higher orders in frequency, generating
higher time derivatives in the corresponding local equation
for the mean response. In particular, the cubic-order
correction gives rise to a term proportional to the jerk,
${\rm d}^3 x/{\rm d}t^3$ \cite{jerk}.
These higher-order terms refine the low-frequency
approximation; the full susceptibility remains necessary
to describe the response beyond its range of validity.

\section{Fluctuation--dissipation relations and inference}
\label{sec:FDT_partial}

What can measurements of $x$ reveal about the hidden
feedback? We compare fluctuations and response
with their equilibrium relation to show how their
combined measurement reconstructs memory and effective
noise. Fluctuation spectra refer to the unforced
stationary state, and the response is measured through
a separate probe. We assume $k_\phi>0$, positive bath
temperatures, and stable dynamics.

\subsection{Fluctuation--dissipation relations}
For the velocity-form GLE, the relevant noise is the
total effective noise $\xi_{\rm eff}=\xi_x-\zeta$.
Since its white and colored contributions are independent,
its spectrum is
\begin{equation}
    S_{\rm eff}(\omega)
    \equiv S_{\xi_{\rm eff}\xi_{\rm eff}}(\omega)
    =2k_BT\gamma_x
    +\frac{2k_BT_\phi\gamma_\phi g^2}
    {k_\phi^2+\omega^2\gamma_\phi^2}.
    \label{eq:effective_noise_spectrum}
\end{equation}
The equilibrium second fluctuation--dissipation relation
(FDT-2) at the visible-bath temperature $T$ would require
\begin{equation}
    S_{\rm eff}(\omega)
    =2k_BT\,\operatorname{Re}
    [\gamma_x+\Gamma_x(\omega)].
    \label{eq:FDT2_freq}
\end{equation}
The static feedback contribution is included in
$k_{\rm eff}$ and does not enter the dissipative friction.
Using the noise spectrum and the friction kernel, their
mismatch is
\begin{align}
    \mathcal V(\omega)
    &\equiv S_{\rm eff}(\omega)
    -2k_BT\,\operatorname{Re}
    [\gamma_x+\Gamma_x(\omega)]
    \nonumber\\
    &=\frac{2k_B\gamma_\phi g(gT_\phi-hT)}
    {k_\phi^2+\omega^2\gamma_\phi^2}.
    \label{eq:FDT_mismatch}
\end{align}
For $g\neq0$, it vanishes precisely when
$gT_\phi=hT$, the tuned-equilibrium condition for
the joint dynamics (App.~\ref{app:App_Detailed}).
Negative feedback, $gh<0$, instead gives
$\mathcal V(\omega)>0$ at every finite frequency.
For $g=0$, $x$ obeys its equilibrium FDT even if
it drives a dissipative hidden variable through
$h\neq0$.

The mismatch can be tested using the observable alone.
The spectrum satisfies
\begin{equation}
    S_{xx}(\omega)
    =|\chi_{xx}(\omega)|^2S_{\rm eff}(\omega).
    \label{eq:spectrum_response_noise}
\end{equation}
Together with Eq.~(\ref{eq:chi_kernel_bridge}),
this gives
\begin{equation}
    S_{xx}(\omega)
    +\frac{2k_BT}{\omega}
      \operatorname{Im}\chi_{xx}(\omega)
    =|\chi_{xx}(\omega)|^2\mathcal V(\omega).
    \label{eq:FDT1_mismatch}
\end{equation}
The zero-frequency expression is understood by
continuity. When $\mathcal V=0$, the left-hand
side vanishes, recovering the first
fluctuation--dissipation relation (FDT-1).
Thus, the mismatch between memory friction and
effective noise appears directly as a violation
of the observable fluctuation--response relation.

\subsection{Inferring memory and effective noise}

When the hidden coordinate is inaccessible,
can its dynamical influence be reconstructed from
$x$~\cite{active_probing}?
At equilibrium and known temperature, FDT-1
determines the dissipative response from the
spontaneous spectrum; causality and suitable
high-frequency behavior then allow reconstruction
of the full susceptibility through
Kramers--Kronig relations.
Away from equilibrium, the spectrum alone generally
cannot separate the unknown response and noise
in Eq.~(\ref{eq:spectrum_response_noise}).

Active probing supplies the missing information:
the amplitude and phase of the mean response to
a known force determine $\chi_{xx}(\omega)$.
For calibrated bare stiffness and friction,
Eq.~(\ref{eq:chi_kernel_bridge}) then yields
\begin{equation}
    K_x(\omega)
    =\chi_{xx}^{-1}(\omega)-k_x-i\omega\gamma_x.
    \label{eq:kernel_reconstruction}
\end{equation}
The static response determines only $k_{\rm eff}$,
not $k_x$. In the present model, sufficiently
high-frequency measurements offer a calibration
route through
$\chi_{xx}^{-1}(\omega)
=i\omega\gamma_x+k_x+O(\omega^{-1})$.
The velocity-memory kernel follows from
Eq.~(\ref{eq:kernel_decomposition}).
More generally, exponential representations of
inferred kernels provide finite-dimensional
Markovian embeddings
\cite{mass1,Prony_series1,Prony_series2}.  The effective-noise power spectrum follows by dividing
the measured $S_{xx}$ by $|\chi_{xx}|^2$ in
Eq.~(\ref{eq:spectrum_response_noise}).
Subtracting the known white-bath contribution
$2\gamma_xk_BT$ isolates the colored noise $S_{\zeta\zeta}$.
%The reconstructed noise and friction can then
%be compared through Eq.~(\ref{eq:FDT_mismatch}).

These measurements determine an effective memory
and noise description over the resolved frequency
range, but do not uniquely identify the hidden
degrees of freedom or their microscopic interactions.
The fluctuation--response violation also determines
visible-bath heat dissipation through the
Harada--Sasa relation. How this constrains the
total maintenance cost is the subject of the
next section.

\section{Entropy production}
\label{sec:EP}

What is the thermodynamic cost of maintaining feedback,
and does suppressing the observable's response also
reduce dissipation? We address these questions by
separating the cost of sustaining the stationary
feedback dynamics from the additional dissipation
caused by external driving. We also ask how much of
this cost can be inferred from observing $x$ alone.
Throughout, by convention heat is positive when transferred into
a reservoir. The entropy balance and supporting derivations are
collected in App.~\ref{app:App_EP}.

\subsection{Housekeeping entropy production}
\label{sec:EntropyA}

In the absence of external driving, the stationary
system entropy is constant and the total entropy-production
rate equals the entropy flow into the two reservoirs:
\begin{equation}
    \dot S_{\rm hk}
    =\frac{\langle\dot Q_x\rangle}{T}
     +\frac{\langle\dot Q_\phi\rangle}{T_\phi}.
    \label{eq:S_hk}
\end{equation}
This housekeeping rate quantifies the cost of maintaining
the nonequilibrium steady state~\cite{Loos_2020}.
The heat currents are
\begin{equation}
    \langle\dot Q_x\rangle=-gC_{\phi\dot x},
    \qquad
    \langle\dot Q_\phi\rangle=hC_{\phi\dot x},
    \label{eq:QxQphi}
\end{equation}
where stationarity implies
$\langle x\dot\phi\rangle=-\langle\phi\dot x\rangle$.
Using the covariances in App.~\ref{app:Covariances},
\begin{equation}
    C_{\phi\dot x}
    \equiv\langle\phi\dot x\rangle
    =\frac{-k_xC_{x\phi}-gC_{\phi\phi}}{\gamma_x}
    =\frac{k_B(hT-gT_\phi)}
    {k_x\gamma_\phi+k_\phi\gamma_x}.
    \label{eq:phixdot_cov}
\end{equation}
The products defining heat are understood in the
Stratonovich sense~\cite{VanKampen1992}. For the cross-correlation above,
independence of the microscopic noises makes the
It\^o and Stratonovich averages identical.

Consequently \cite{Loos_2020},
\begin{equation}
    \dot S_{\rm hk}
    =\frac{k_B(hT-gT_\phi)^2}
    {TT_\phi(k_x\gamma_\phi+k_\phi\gamma_x)}
    \geq0.
    \label{eq:S_tot_expression}
\end{equation}
It vanishes precisely at tuned equilibrium,
$gT_\phi=hT$.
For negative feedback, $gh<0$, both stationary
heat currents are strictly positive.
For positive feedback, the currents have opposite
signs unless both vanish; their temperature-weighted
sum remains nonnegative.
A reduced stationary variance of $x$ therefore need
not correspond to heat extraction from its reservoir.

\subsection{Dissipation inferred from partial observation}
\label{sec:partial_observation_EP}

What can measurements of $x$ reveal about dissipation?
A passive time-reversal test cannot detect it in this
model: the unforced stationary process $x(t)$ is scalar
and Gaussian, and its even autocovariance makes all
finite-dimensional distributions invariant under time
reversal~\cite{PhysRevE.85.061127}.
Thus, observed trajectories have no statistical arrow
of time even when the joint dynamics dissipates.
This does not imply that dissipation is inaccessible:
combining spontaneous fluctuations with the response
to an external probe reveals the heat flow into the
visible bath.

Specifically, the Harada--Sasa relation~\cite{Harada2005}
determines the visible-bath entropy flow ,
\begin{equation}
\begin{aligned}
    \dot S_{\rm vis}&\equiv\frac{\langle\dot Q_x\rangle}{T}\\
    &=\frac{\gamma_x}{T}\int_{-\infty}^{\infty}
    \frac{{\rm d}\omega}{2\pi}
    \left[\omega^2 S_{xx}(\omega)
    +2k_BT\omega\operatorname{Im}\chi_{xx}(\omega)\right].
\end{aligned}
\label{eq:harada_sasa}
\end{equation}
This entropy flow need not be nonnegative and is
distinct from the irreversibility of the observed
paths, which vanishes here.
Using the mismatch $\mathcal V(\omega)$ defined in
Sec.~\ref{sec:FDT_partial}, it can also be written as
\begin{equation}
    \dot S_{\rm vis}
    =\frac{\gamma_x}{T}
    \int_{-\infty}^{\infty}\frac{{\rm d}\omega}{2\pi}
    \omega^2|\chi_{xx}(\omega)|^2\mathcal V(\omega).
    \label{eq:kernel_noise_form}
\end{equation}
Evaluating the spectral integral
(App.~\ref{app:App_EP}) gives explicitly,
\begin{equation}
    \dot S_{\rm vis}
    =\frac{k_Bg(gT_\phi-hT)}
    {T(k_x\gamma_\phi+k_\phi\gamma_x)}.
    \label{eq:S_app_explicit}
\end{equation}

% \cmt{The visible-bath entropy flow also can be related to the hidden fluctuation and memory-kernel;
% \begin{align}\label{eq:S_app_Memory}
% \dot{S}_{\text{app}}(t) =& \frac{1}{T} [ \int_0^\infty K_x(\tau) \langle x(t-\tau) \dot{x}(t) \rangle \,d\tau \nonumber\\
% &+ \langle (\kappa_{\rm eff}(t) - \xi_x(t) ) \dot{x}(t) \rangle ].
% \end{align}
% An alternative interpiiation of the visible-bath entropy flow therefore is a position-velocity correlationistic contribution weighted by how strongly the system remembers that past state via the kernel $K_x(\tau)$.}

Combining the stationary heat-current expressions,
as also derived by Loos and Klapp~\cite{Loos_2020},
gives, for $g\neq0$, the exact relation between
visible-bath entropy flow  and total housekeeping
entropy production:
\begin{equation}
    \dot S_{\rm hk}
    =\left(1-\frac{hT}{gT_\phi}\right)
     \dot S_{\rm vis}.
    \label{eq:housekeeping_apparent_relation}
\end{equation}
As a direct consequence, in the negative-feedback
regime $gh<0$,
\begin{equation}
    0<\dot S_{\rm vis}<\dot S_{\rm hk}.
    \label{eq:visible_dissipation_bound}
\end{equation}
Thus, the measured visible-bath entropy flow  provides
a lower bound on the maintenance cost in this regime.
This inequality is not universal for partial
observation: outside negative feedback,
$\dot S_{\rm vis}$ can be negative or bigger than $\dot S_{\rm hk}$.

Within the assumed two-variable model, measurements
of the fluctuation spectrum and the force response
also determine the missing factor in
Eq.~(\ref{eq:housekeeping_apparent_relation}).
For $k_\phi>0$,
\begin{equation}
    \frac{
        2k_BT\operatorname{Re}\Gamma_x(\omega)}
        {S_{\zeta\zeta}(\omega)}
    =\frac{hT}{gT_\phi},
    \qquad g\neq0.
    \label{eq:hidden_cost_factor}
\end{equation}
The right-hand side is frequency independent and can
be inferred from the friction memory kernel and noise reconstruction
of Sec.~\ref{sec:FDT_partial}.
Hence, the total housekeeping rate can be reconstructed
without separately determining all hidden parameters.
This conclusion relies on the specified model with
one auxiliary coordinate and independent thermal
noises; it does not account for additional unmodelled
sources of dissipation.

Even the mean response alone constrains the maintenance
cost within this model. For negative feedback,
the exact housekeeping rate contains
$(hT-gT_\phi)^2=(|h|T+|g|T_\phi)^2$.
Using $(a+b)^2\geq4ab$ therefore gives 
\begin{equation}
    \dot S_{\rm hk}
    \geq
    \frac{4k_B|gh|}
         {k_x\gamma_\phi+k_\phi\gamma_x}
    =
    4k_B(-\kappa)\frac{a_xa_\phi}{a_x+a_\phi}.
    \label{eq:response_cost_bound}
\end{equation}
The right-hand side depends only on $a_x$, $a_\phi$,
and $gh/(\gamma_x\gamma_\phi)$, which can be obtained
by fitting the frequency-dependent susceptibility.
Thus, within this model, response measurements alone
give a lower bound on housekeeping dissipation,
without knowledge of the bath temperatures.
Equality holds when $|h|T=|g|T_\phi$.
At fixed bare relaxation rates, stronger static
response suppression raises this minimum maintenance
cost; slowing the dynamics can instead reduce the
dissipation rate without changing static suppression.

Partial observations and reduced descriptions can
provide information about entropy production, but
what can be inferred depends on the available
measurements and on knowledge of the hidden
dynamics~\cite{fsph-437v,PhysRevResearch.6.013190}. It is known that an exact reduced GLE need not preserve the full
system's entropy production when hidden variables
are eliminated~\cite{PhysRevResearch.6.013190}.

\subsection{Stationary precision and maintenance cost}
\label{sec:var}
We now ask how tightly feedback can keep the observable
near its stationary mean and what dissipation is required
to maintain this precision.
We characterize the precision of maintaining $x$
near its stationary mean by the normalized variance
\begin{equation}
    \nu\equiv
    \frac{C_{xx}}{C_{xx}^{(0)}}
    =\frac{k_xC_{xx}}{k_BT}
    =\frac{T_{\rm eff}}{T}.
    \label{eq:normalized_variance_cost}
\end{equation}
Values $\nu<1$ describe variance suppression, while
$\nu=1$ is the variance-neutral condition.

\begin{figure}
    \centering
    \includegraphics[width=\linewidth]
    {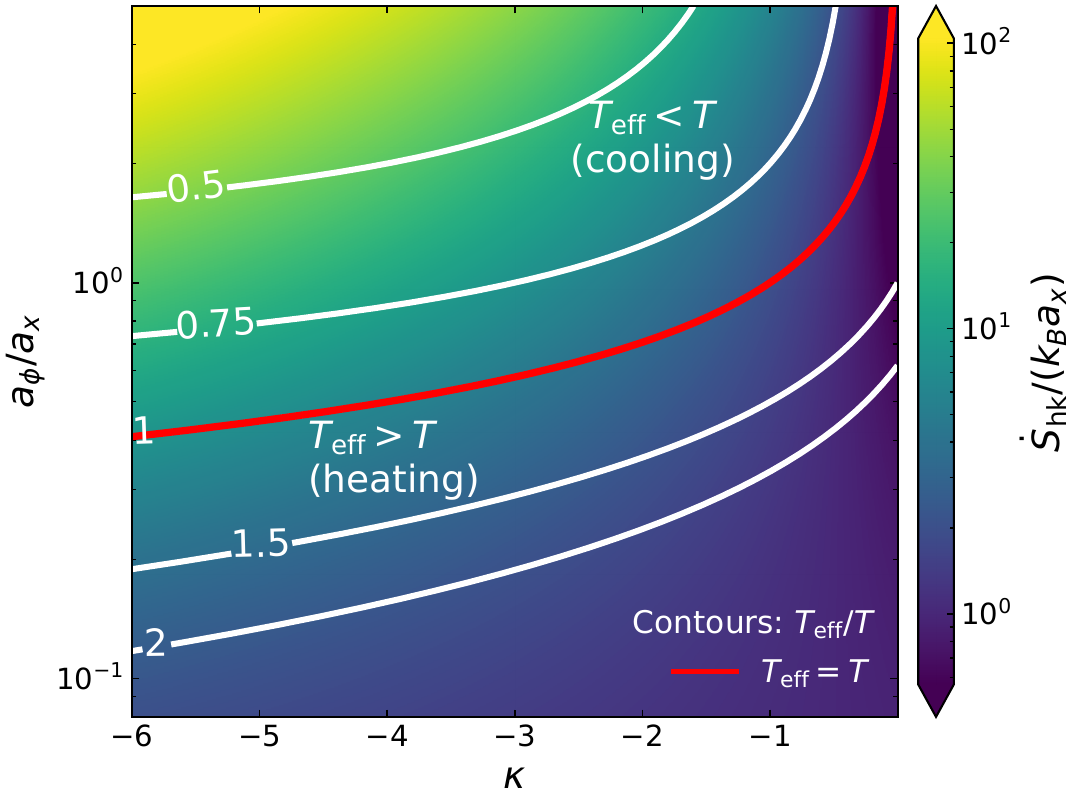}
    % TODO: State the fixed temperatures, friction
    % coefficients, coupling asymmetry, and which
    % parameters generate the two plotted axes.
    \caption{
    Stationary variance and maintenance cost in the
    negative-feedback regime.
    Color shows $\dot S_{\rm hk}/(k_Ba_x)$ as a
    function of $\kappa$ and $a_\phi/a_x$.
    White contours indicate the normalized variance
    $\nu=T_{\rm eff}/T$; the red contour marks the
    variance-neutral condition $\nu=1$.
    Values below and above unity represent narrower
    and broader stationary distributions relative
    to the uncoupled observable.
    The landscape describes a specified parameter
    family rather than a universal relation between
    variance and dissipation. Temperatures are fixed to $T=T_\phi=1$, and $g=1$.
    }
    \label{fig:stationary_cost_sharpness}
\end{figure}

Fig.~\ref{fig:stationary_cost_sharpness} compares
$\nu$ with the housekeeping cost along a specified
family of negative-feedback systems.
Equal-variance contours illustrate that the same
stationary precision can be maintained at different
thermodynamic costs.
The variance-neutral line carries finite dissipation
for nonzero negative feedback. 
Complementary to this stationary comparison,
Ref.~\cite{pareto} examines the trade-off between
finite-time variance-neutral error and dissipation
during relaxation toward the target variance.

Such comparisons require a specified parameter family:
$\kappa$ and $a_\phi/a_x$ alone do not fix the coupling
asymmetry or hidden-noise strength, however, in our case, the parameter $g$ is fixed to $g=1$. In Ref. \cite{Loos_2020} is shown the behaviour of the housekeeping entropy for asymmetrical coupling $h/g$ for $a_\phi/a_x=1$. 
Moreover, stationary variance alone cannot impose
a nonzero absolute entropy-production-rate bound.
Multiplying both friction coefficients by the same
factor at fixed temperatures and force parameters
preserves the stationary distribution while slowing
the dynamics and reducing the housekeeping rate.
A full precision--cost constraint must therefore also
specify dynamical requirements or fixed timescales.

\subsection{Entropy production under external driving}
\label{sec:time_dependent_EP}
We next ask how an external force changes the dissipation
and whether suppressing the observable's response also
reduces the energetic cost of operating the full feedback system.
\subsubsection{Drive-induced dissipation and external work}
\label{sec:injected_power}

A deterministic additive force changes the means
$m_x(t)=\langle x(t)\rangle$ and
$m_\phi(t)=\langle\phi(t)\rangle$, but leaves a
stationary covariance matrix unchanged.
(In contrast to Sec.~\ref{sec:Adaptive_Response} we define $m_\alpha$ to make explicit the
distinction between mean motion and fluctuations.)
Once covariance transients have decayed, the joint
distribution is therefore a translated stationary
Gaussian with constant system entropy.
The total entropy-production rate separates exactly as
\begin{equation}
    \begin{aligned}
        \dot S_{\rm tot}(t)&=\dot S_{\rm hk}+\dot S_{\rm ex}(t),\\
        \dot S_{\rm ex}(t)&=\frac{\gamma_x}{T}\dot m_x^2
        +\frac{\gamma_\phi}{T_\phi}\dot m_\phi^2\geq0.
    \end{aligned}
    \label{eq:EP_decomposition}
\end{equation}
Here, the subscript ``ex'' denotes the drive-induced
increment relative to the undriven stationary state.
Equation~(\ref{eq:EP_decomposition}) follows by splitting
each coordinate into its mean and stationary
fluctuations: the latter retain their housekeeping
heat currents, while the mean motion dissipates
$\gamma_\alpha\dot m_\alpha^2$ into bath $\alpha$.
An explicit derivation using the probability current
is given in App.~\ref{app:App_EP}.
A constant force produces only transient additional
dissipation, since both mean velocities eventually
vanish.

For a harmonic force $f_{\rm ext}(t)=f_0\cos(\omega t)$,
the cycle-averaged increment is
\begin{equation}
    \overline{\dot S}_{\rm ex}
    =\frac{f_0^2\omega^2}{2}
    \left[
        \frac{\gamma_x}{T}|\chi_{xx}(\omega)|^2
        +\frac{\gamma_\phi}{T_\phi}
         |\chi_{\phi x}(\omega)|^2
    \right].
    \label{eq:S_ex_harmonic_final}
\end{equation}
The two positive terms are the additional entropy
flows into the visible and hidden reservoirs.
Equivalently,
\begin{equation}
    \overline{\dot S}_{\rm ex}
    =\frac{f_0^2\omega^2}{2}|\chi_{xx}(\omega)|^2
    \left[
        \frac{\gamma_x}{T}
        +\frac{\gamma_\phi h^2}
        {T_\phi(k_\phi^2+\omega^2\gamma_\phi^2)}
    \right].
    \label{eq:S_ex_response_form}
\end{equation}
For $g\neq0$ and $k_\phi>0$, the hidden contribution
inside the brackets can also be written as
$(h/gT_\phi)\operatorname{Re}\Gamma_x$.

The power supplied by the external force is instead
\begin{equation}
    \begin{aligned}
        \overline{\dot W}_{\rm ext}
        &=-\frac{f_0^2\omega}{2}\operatorname{Im}\chi_{xx}(\omega)\\
        &=\frac{f_0^2\omega^2}{2}|\chi_{xx}(\omega)|^2
        \left[\gamma_x+\operatorname{Re}\Gamma_x(\omega)\right].
    \end{aligned}
    \label{eq:injected_power}
\end{equation}
The second form assumes $k_\phi>0$.
Unlike $\overline{\dot S}_{\rm ex}$, this power can
be negative when the active feedback supplies work
to the external protocol. The connection between adaptive response and work
extraction was previously discussed by
Wang and Tang~\cite{WangTang2016}.
Even at equal bath temperatures,
$\overline{\dot W}_{\rm ext}$ generally differs from
$T\overline{\dot S}_{\rm ex}$ because nonreciprocal
coupling supplies or absorbs additional work.
Over a driving period, the changes of the quadratic
potentials average to zero, giving the interesting work--entropy
relation
\begin{equation}
    \overline{\dot S}_{\rm ex}
    =\frac{\overline{\dot W}_{\rm ext}}{T}
    +\left(\frac{h}{T_\phi}-\frac{g}{T}\right)
     \overline{m_\phi\dot m_x}.
    \label{eq:driven_energy_balance}
\end{equation}
For equal bath temperatures, the second term multiplied
by $T$ is the drive-induced work supplied by the
nonreciprocal coupling. Thus, the external force can
receive net work while the drive-induced entropy
production remains nonnegative. Here, we explicitly distinguish external power from
drive-induced entropy production and compare both
with response suppression and the housekeeping cost.

\begin{figure}
    \centering
    \includegraphics[width=1\linewidth]{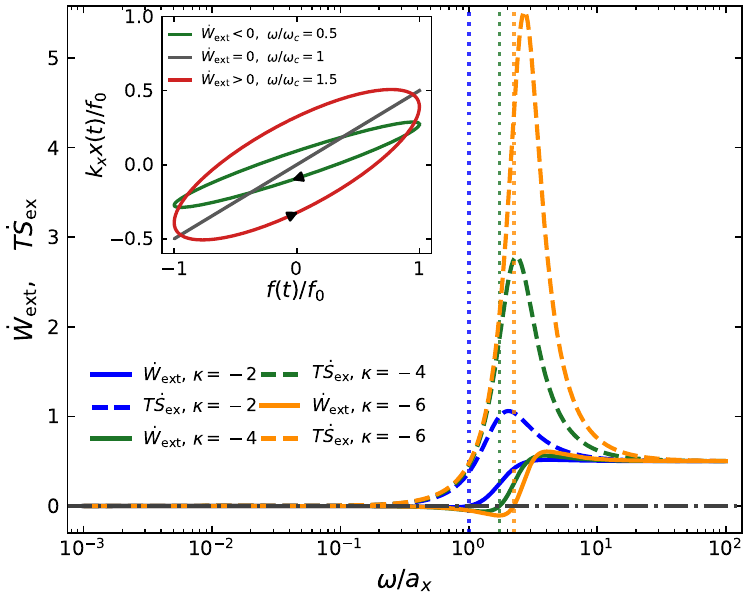}
\caption{
Frequency dependence of the external power
$\overline{\dot W}_{\rm ext}$ (solid lines) and the
drive-induced entropy-production rate
$T\overline{\dot S}_{\rm ex}$ (dashed lines) for different
values of the feedback parameter $\kappa$.
The blue, green, and orange curves correspond to
$\kappa=-2$, $-4$, and $-6$, respectively.
The vertical dotted lines indicate the corresponding
zero crossings of $\overline{\dot W}_{\rm ext}$.
The inset shows representative hysteresis loops
($x(t)$ versus $f(t)$) in the long-time periodic steady state
for negative, zero, and positive external power,
illustrating the reversal of the loop orientation associated
with work extraction for $\kappa=-4$ in the regime of effective
negative friction (see Sec.~\ref{sec:velocity_GLE}). 
The parameters are $g=f_0=T_\phi=T=a_x=a_\phi=1$.
}
    \label{fig:work_entropy_frequency}
\end{figure}
Fig.~\ref{fig:work_entropy_frequency} illustrates the
distinct frequency dependence of the external power and
the drive-induced entropy production for different values
of the feedback parameter $\kappa$. While
$\overline{\dot S}_{\rm ex}$ remains non-negative, the
external power $\overline{\dot W}_{\rm ext}$ can become
negative over a finite frequency range, indicating net
work extraction by the external protocol. The inset
illustrates the corresponding reversal of the hysteresis
loop: negative external power is associated with a
clockwise cycle, whereas positive external power
corresponds to the opposite orientation.

This behavior is directly related to the frequency-dependent
effective dissipation (see right hand side of eq.~(\ref{eq:injected_power})),
\begin{equation}
    \gamma_{\rm diss}(\omega)
    \equiv
    \gamma_x+\operatorname{Re}{\Gamma}_x(\omega)
    =
    \gamma_x+
    \frac{gh\gamma_\phi}
    {k_\phi^2+\omega^2\gamma_\phi^2},
\end{equation}
as the sign of $\overline{\dot W}_{\rm ext}$ is
determined by the sign of $\gamma_{\rm diss}(\omega)$. For sufficiently strong negative feedback,
$gh<-\gamma_x k_\phi^2/\gamma_\phi$, the effective
dissipation changes sign at the critical frequency
\begin{equation}
    \omega_c
    =
    \frac{1}{\gamma_\phi}
    \sqrt{-\frac{gh\gamma_\phi}{\gamma_x}-k_\phi^2}.
\end{equation}
Consequently, $\overline{\dot W}_{\rm ext}<0$ for
$0<\omega<\omega_c$, and positive
for $\omega>\omega_c$. In the low-frequency limit,
$\gamma_{\rm diss}(\omega)\to\gamma_{\rm eff}$, where
$\gamma_{\rm eff}$ is the effective friction introduced
in Sec.~\ref{sec:velocity_GLE}. Negative effective
friction therefore provides a low-frequency criterion
for work extraction, while $\omega_c$ determines the
frequency range over which it occurs.

The coexistence of negative external power and positive
drive-induced entropy production highlights that work
extraction does not imply negative entropy production:
the active feedback can supply work to the external
protocol while the driven dynamics continues to dissipate
energy into the reservoirs.

\subsubsection{Adaptive response and operating cost}
\label{sec:dynamic_adaptation_cost}
\begin{figure*}
    \centering
    \includegraphics[width=1\linewidth]
    {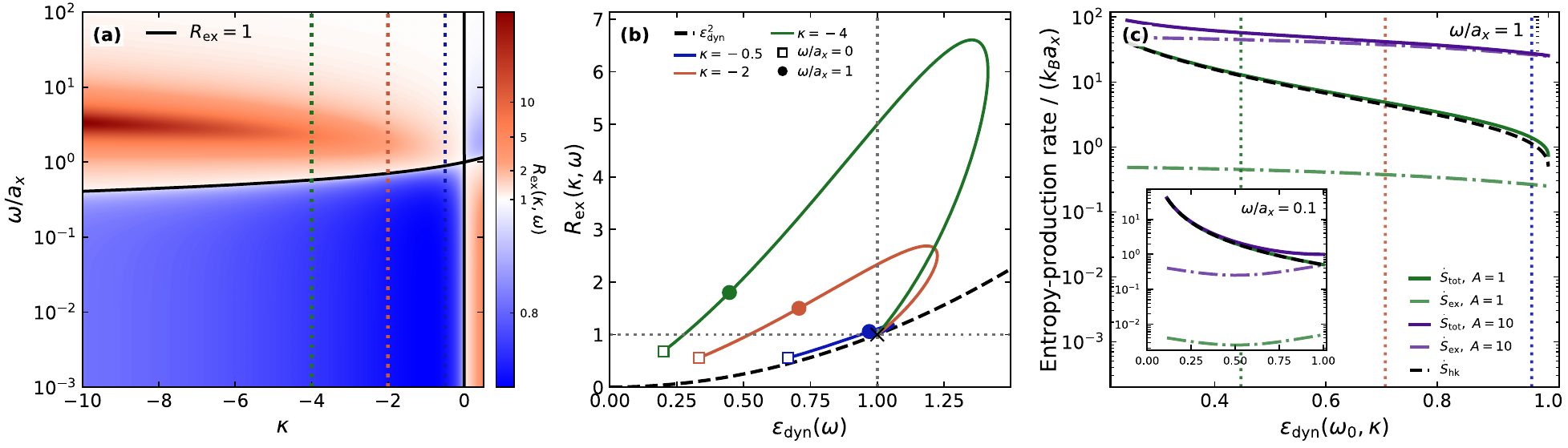}
\caption{
Adaptive response and dissipation cost as functions of the
feedback strength, driving frequency, and forcing amplitude.
\textbf{(a)} Ratio $R_{\rm ex}(\omega)$ of the drive-induced entropy
production to that of the uncoupled reference system, shown
as a function of the feedback parameter $\kappa$ and the
reduced frequency $\omega/a_x$. The black solid contour
marks $R_{\rm ex}=1$. The vertical dotted
lines indicate selected values of $\kappa$.
\textbf{(b)} $R_{\rm ex}$ versus the dynamical suppression factor
$\epsilon_{\rm dyn}(\omega)$ for selected values of $\kappa$.
The black dashed line shows the reference relation
$R_{\rm ex}=\epsilon_{\rm dyn}^2$, while the open squares
and filled circles mark $\omega/a_x=0$ and $1$,
respectively. The dotted lines indicate
$R_{\rm ex}=1$ and $\epsilon_{\rm dyn}=1$.
\textbf{(c)} Total entropy-production rate
$\dot S_{\rm tot}=\dot S_{\rm hk}+\dot S_{\rm ex}$
(solid lines) and drive-induced contribution
$\dot S_{\rm ex}/k_Ba_x$, as functions of
$\epsilon_{\rm dyn}(\omega_0,\kappa)$ for dimensionless forcing
amplitudes $A=1$ and $10$, where
$A=f_0/\sqrt{k_x k_B T}$, at $\omega_0/a_x=1$.
The black dashed line shows the housekeeping contribution
$\dot S_{\rm hk}/(k_Ba_x)$. The inset displays the
corresponding rates at $\omega_0/a_x=0.1$. The vertical
dotted lines mark selected values of $\kappa$. For all panels,
$T=T_\phi=g=a_x=a_\phi=1$.
}
\label{fig:adaptive_response_cost}
\end{figure*}

We now compare the driven feedback system with the
uncoupled observable to determine when response suppression
reduces dissipation and how the maintenance cost of
feedback affects this benefit.
For this, we define
\begin{equation}
    \overline{\dot S}_{\rm ex}^{(0)}
    =\frac{f_0^2\gamma_x\omega^2}
    {2T(k_x^2+\gamma_x^2\omega^2)},
    \qquad
    R_{\rm ex}(\omega)
    =\frac{\overline{\dot S}_{\rm ex}}
           {\overline{\dot S}_{\rm ex}^{(0)}}.
    \label{eq:R_ex_definition}
\end{equation}
The reference (with superscript (0)) is $g=h=0$, and the ratio at zero
frequency is understood as a limit.
Using Eq.~(\ref{eq:dynamic_adaptation_error}),
\begin{equation}
    R_{\rm ex}(\omega)
    =\epsilon_{\rm dyn}^2(\omega)
    \left[
        1+
        \frac{T\gamma_\phi h^2}
        {T_\phi\gamma_x
        (k_\phi^2+\omega^2\gamma_\phi^2)}
    \right].
    \label{eq:response_driven_cost_identity}
\end{equation}
This identity separates two competing effects:
suppression of the observable motion reduces
visible-bath dissipation, while motion of the
auxiliary variable adds a positive cost.
Consequently, improved response suppression does
not necessarily reduce the total driven dissipation.

For $k_\phi>0$, the quasistatic ratio is
\begin{equation}
    R_{\rm ex}(0)
    =
    \frac{
        1+\dfrac{T\gamma_\phi h^2}
        {T_\phi\gamma_x k_\phi^2}
    }{(1-\kappa)^2}.
    \label{eq:R_ex_low_frequency}
\end{equation}
Whether negative feedback lowers this ratio below
unity depends on the coupling asymmetry, temperatures,
and frictions.
At high frequencies,
\begin{equation}
    \overline{\dot S}_{\rm ex}
    \longrightarrow\frac{f_0^2}{2\gamma_xT},
    \qquad
    R_{\rm ex}\longrightarrow1.
    \label{eq:S_ex_high_frequency}
\end{equation}

The complete operating cost $\overline{\dot S}_{\rm tot}$ also includes maintenance. At fixed $g\neq0$, temperatures, stiffnesses, and
frictions, increasing $|h|$ in the negative-feedback
direction raises the housekeeping rate.
Savings in driven dissipation can therefore coexist
with a larger total operating cost.
Their relative importance also depends on the forcing
amplitude: the driven contribution scales as $f_0^2$,
whereas the housekeeping contribution is independent
of the imposed signal.

Figure~\ref{fig:adaptive_response_cost}(a) shows that the
effect of feedback strength and the driving frequency on the drive-induced dissipation.
At low frequencies, $R_{\rm ex}$ can fall below unity,
indicating that the feedback reduces the dissipation
relative to the uncoupled reference. As the frequency
increases, $R_{\rm ex}$ may exhibit a pronounced maximum,
before decreasing towards its high-frequency limit
$R_{\rm ex}\to1$. Thus, the dissipative benefit of feedback
is frequency-dependent and can be lost at intermediate
frequencies, even when it is present in the quasistatic
regime.

Panel ~\ref{fig:adaptive_response_cost}(b) further illustrates this behavior by comparing
$R_{\rm ex}$ with the dynamical suppression factor
$\epsilon_{\rm dyn}$. In the low-frequency regime, both
quantities can be substantially smaller than unity,
showing that the feedback can simultaneously suppress
the observable response and reduce the associated
dissipation. However, the two quantities do not generally
coincide: the additional dissipation associated with the
auxiliary variable shifts $R_{\rm ex}$ above
$\epsilon_{\rm dyn}^2$, as expressed by
Eq.~(\ref{eq:response_driven_cost_identity}). The
deviation from the black dashed curve therefore quantifies
the additional dissipative contribution of the auxiliary
dynamics. At finite frequencies, the non-monotonic
trajectories further show that the same degree of response
suppression need not correspond to the same dissipative
cost.

~\ref{fig:adaptive_response_cost}(c) compares the total entropy-production rate with
its drive-induced contribution at $\omega_0/a_x=1$,
while the inset shows the corresponding quantities at
the lower frequency $\omega_0/a_x=0.1$. In both cases,
the total rate includes the housekeeping contribution
required to maintain the feedback. Comparing the two
forcing amplitudes highlights the different scaling of
these contributions: $\dot S_{\rm ex}$ increases
quadratically with the forcing amplitude, whereas
$\dot S_{\rm hk}$ is independent of it. Consequently,
the housekeeping cost has a greater relative importance
for weaker forcing, while the drive-induced contribution
becomes more prominent at larger amplitudes. The inset
shows that this balance also depends on the driving
frequency, so that the operating cost cannot be inferred
from the response suppression alone.

Overall, the figure highlights two distinct aspects of
adaptive feedback: its ability to suppress the response
and reduce the drive-induced dissipation in the
low-frequency regime, and the additional cost of
maintaining the feedback. Whether adaptation is
dissipatively advantageous therefore depends on the
driving frequency, the feedback parameters, and the
forcing amplitude.

\section{Information flow, storage, and readout}
\label{sec:mutual_Inf}
\label{sec:Information_Theory}
Feedback allows a hidden variable to retain information
about an external input and influence the future evolution
of the observable. How much information is stored in the hidden variable, how does knowing its state improve predictions of the observable’s future, and how much information about a past input can be recovered by observing \(x\) alone? We address these
questions by distinguishing information flow, predictive
information, and input storage and readout. This also
clarifies why a nonzero memory kernel or finite dissipation
does not, by itself, specify how much information is
available to an observer.
Throughout this section, information is measured in nats,
using natural logarithms without a factor of $k_B$.

\subsection{Correlations and information flow}
We first distinguish statistical dependence from
information flow: how strongly are the two coordinates
correlated, and how does each coordinate's dynamics
change that correlation?
Following the analysis of nonreciprocal systems by
Loos and Klapp~\cite{Loos_2020} (the reciprocal case is covered in |\cite{Allahverdyan_2009}), we relate these
quantities to stationary heat flow and dissipation.
For the unforced stationary Gaussian state, the mutual
information between the two coordinates is
\begin{equation}
    \begin{aligned}
        \mathcal{I}(x;\phi)&=\int P(x,\phi)
        \ln\frac{P(x,\phi)}{P_x(x)P_\phi(\phi)}\,{\rm d}x\,{\rm d}\phi\\
        &=\frac12\ln\frac{C_{xx}C_{\phi\phi}}{\det\Sigma}.
    \end{aligned}
    \label{eq:equal_time_MI}
\end{equation}
Here, the $P_\alpha$ are marginal densities, with $\alpha\in\{x,\phi\}$, and the stationary covariance $\sum$ is given in App. \ref{app:Covariances}. $\mathcal I(x;\phi)$ quantifies instantaneous statistical dependence,
but does not identify its dynamical origin.

For bipartite diffusion, the change of mutual information
can be decomposed according to the two components of
the probability current~\cite{Loos_2020,Parrondo:Nature, Allahverdyan_2009, Hartich2014}:
\begin{equation}
    \begin{aligned}
        \frac{{\rm d}\mathcal{I}(x;\phi)}{{\rm d}t}&=\dot{I}_x+\dot{I}_\phi,\\
        \dot{I}_\alpha&=\int J_\alpha\,\partial_\alpha
        \ln\frac{P}{P_xP_\phi}\,{\rm d}x\,{\rm d}\phi.
    \end{aligned}
    \label{eq:subsystem_information_flows}
\end{equation}
Here $J_\alpha$ is the $\alpha$-component of the
joint probability current defined in
App.~\ref{app:App_EP}. A positive $\dot{I}_\alpha$ means that the dynamics of
coordinate $\alpha$ increases the instantaneous mutual
information.
In a stationary state, $\dot{I}_x+\dot{I}_\phi=0$, although
the individual contributions need not vanish \cite{Allahverdyan_2009}.

For the present stationary Gaussian process,
\begin{equation}
    \dot{I}_x
    =\frac{C_{x\phi}}{\det\Sigma}\,
      C_{\phi\dot x},
    \qquad
    \dot{I}_\phi=-\dot{I}_x.
    \label{eq:Gaussian_information_flow}
\end{equation}
Combining this expression with the visible-bath entropy
flow in Sec.~\ref{sec:partial_observation_EP} gives
\begin{equation}
    \dot{I}_x
    =-\frac{T C_{x\phi}}{g\,\det\Sigma}\,
      \dot S_{\rm vis},
    \qquad g\neq0.
    \label{eq:information_apparent_entropy}
\end{equation}
Thus, the same stationary heat circulation contributes to
both quantities, but information flow also depends
on the equal-time correlations.

The contribution of coordinate $\alpha$
to the total entropy-production rate,
$\dot S_{\rm prod}^{\,\alpha}$, obeys the subsystem
entropy balance \cite{Allahverdyan_2009, Loos_2020},
\begin{equation}
    \dot S_{\rm prod}^{\,\alpha}
    =
    \frac{{\rm d}S_\alpha}{{\rm d}t}
    +\frac{\langle\dot Q_\alpha\rangle}{T_\alpha}
    -k_B\dot{I}_\alpha
    \geq0,
    \label{eq:subsystem_second_law}
\end{equation}
where $S_\alpha=-k_B\int P_\alpha\ln P_\alpha\,
{\rm d}z_\alpha$ is the marginal Shannon entropy of
subsystem $\alpha$, and heat is positive when energy flows into the corresponding reservoir.
For the stationary observable $x$,
\begin{equation}
    \dot S_{\rm prod}^{\,x}
    =\dot S_{\rm vis}-k_B\dot{I}_x\geq0.
\end{equation}
The two contributions satisfy
$\dot S_{\rm prod}^{\,x}+\dot S_{\rm prod}^{\,\phi}
=\dot S_{\rm tot}$, which reduces to $\dot S_{\rm hk}$
in the unforced stationary state.
Stationarity does not generally make either subsystem
inequality an equality.

Using
$gC_{x\phi}=k_BT(1-T_{\rm eff}/T)$, we find in the
negative-feedback regime
\begin{equation}
    \operatorname{sgn}\dot{I}_x
    =\operatorname{sgn}(T_{\rm eff}-T).
\end{equation}
For nonzero negative feedback, the variance-neutral
line has $C_{x\phi}=0$ and hence
$\mathcal I(x;\phi)=\dot I_x=\dot I_\phi=0$,
although $\dot S_{\rm vis}$ and $\dot S_{\rm hk}$
remain positive.
Visible-bath dissipation therefore cannot be identified
with the amount of information exchanged.

A further distinction arises under a prescribed
deterministic force. Once the covariance is stationary,
the drive translates the Gaussian distribution without
changing its equal-time mutual information.
The subsystem information flows are also unchanged:
the additional mean current has zero average against
the centered Gaussian information gradient.
The drive-induced entropy production of Sec.~\ref{sec:EP}
can therefore increase without changing these information
measures.

% \cmt{The introduction of information as quantity flowing between the heat baths rends us a new way to interprete the feedback loop, with the two-variable system now being a physical information processing engine. The (in)equality in Eq.~\ref{eq:subsystem_second_law} reveals that "information" flowing into a given heat bath can be interpreted as heat flowing in. Especially, when reminding the visible-bath entropy flow in one bath being represented via integration over the memory stored inside the auxiliary variable in Eq.\ref{eq:S_app_Memory}, the notion of work being stored in the "memory" of the system now really translates to information given to the hidden dynamics, and some of it given back over time. Especially, it is also forgotten at a certain rate, quantified by the decay-time of the memory-kernel.}

\subsection{Hidden information and dynamical memory}
\label{sec:predictive_information}

Equal-time correlations do not determine whether the hidden state
contains information about the future of the observable. We therefore
ask whether measuring \(\phi_t\), in addition to \(x_t\), improves the
prediction of \(x_{t+\tau}\). The corresponding finite-lag conditional
mutual information is
\begin{equation}
    \mathcal P_\phi(\tau)
    \equiv
    \mathcal{I}(\phi_t;x_{t+\tau}\mid x_t),
    \qquad \tau>0.
    \label{eq:hidden_predictive_information}
\end{equation}
Thus, $\mathcal P_\phi(\tau)$ measures how much knowing
$\phi_t$ improves prediction of $x_{t+\tau}$ beyond
what is already known from $x_t$~\cite{Hartich2014, Allahverdyan_2009}.
It is an information quantity at a specified time lag,
measured in nats.

For the stationary linear process,
\begin{equation}
    \mathbf z(t+\tau)
    =
    G(\tau)\mathbf z(t)
    +
    \boldsymbol{\epsilon}_\tau,
    \qquad
    G(\tau)=e^{A\tau},
    \label{eq:OU_propagator}
\end{equation}
where \(\boldsymbol{\epsilon}_\tau\) is independent of
\(\mathbf z(t)\) and has covariance
\begin{equation}
    N(\tau)
    =
    2\int_0^\tau
    e^{As}D e^{A^\top s}\,{\rm d}s
    =
    \Sigma-G(\tau)\Sigma G^\top(\tau).
    \label{eq:prediction_noise_covariance}
\end{equation}
Here $G(\tau)=e^{A\tau}$ is the propagator matrix:
its entry $G_{\alpha\beta}(\tau)$ describes how an
initial displacement of coordinate $\beta$ contributes
to the mean displacement of coordinate $\alpha$
after a time $\tau$. Recall that $D=\operatorname{diag}(k_BT/\gamma_x,
k_BT_\phi/\gamma_\phi)$ is the diffusion matrix.
The future observable can therefore be written as
\begin{equation}
    x_{t+\tau}
    =
    G_{xx}(\tau)x_t
    +
    G_{x\phi}(\tau)\phi_t
    +
    \epsilon_{x,\tau}.
    \label{eq:future_x_decomposition}
\end{equation}
Even after \(x_t\) is specified, the hidden state affects the future
whenever \(G_{x\phi}(\tau)\neq0\).

Since the variables are jointly Gaussian, the conditional
mutual information can be expressed as a ratio of
conditional variances:
\[
    \mathcal{I}(X;Y|Z)
    =\frac12\ln\left[
        \frac{\operatorname{Var}(Y|Z)}
             {\operatorname{Var}(Y|X,Z)}
    \right].
\]
Applying this relation to
$\mathcal P_\phi(\tau)=I(\phi_t;x_{t+\tau}|x_t)$
gives
\begin{equation}
    \mathcal P_\phi(\tau)
    =
    \frac12
    \ln\left[
        1+
        \frac{
            G_{x\phi}^2(\tau)
        }{
            N_{xx}(\tau)
        }
        \left(
            C_{\phi\phi}
            -
            \frac{C_{x\phi}^2}{C_{xx}}
        \right)
    \right].
    \label{eq:Gaussian_predictive_information}
\end{equation}
This expression has the form of a Gaussian signal-to-noise ratio. The
predictive signal is determined by the influence
\(G_{x\phi}(\tau)\) of the hidden state and by its conditional
uncertainty
\begin{equation}
    \operatorname{Var}(\phi_t\mid x_t)
    =
    C_{\phi\phi}
    -
    \frac{C_{x\phi}^2}{C_{xx}},
\end{equation}
whereas \(N_{xx}(\tau)\) measures the noise accumulated during the
prediction interval. Hence, predictive information depends both on the
deterministic hidden-to-visible coupling and on fluctuation statistics.

The connection to hidden memory follows from
\begin{equation}
    G_{x\phi}(\tau)
    =
    -\frac{g}{\gamma_x}
    \int_0^\tau
    G_{xx}(\tau-s)e^{-a_\phi s}\,{\rm d}s.
    \label{eq:Gxphi_hidden_relaxation}
\end{equation}
For \(h\neq0\), this can equivalently be expressed explicitly through the
position-memory kernel:
\begin{equation}
    G_{x\phi}(\tau)
    =
    \frac{\gamma_\phi}{h\gamma_x}
    \int_0^\tau
    G_{xx}(\tau-s)K_x(s)\,{\rm d}s.
    \label{eq:Gxphi_memory_kernel}
\end{equation}
Thus, the same hidden relaxation that generates the kernel also
transmits information from the current hidden state into the future of
the observable. However, \(K_x\) alone does not determine
\(\mathcal P_\phi\), because the latter also depends on the conditional
hidden-state variance and on the prediction noise. In particular,
changing the bath temperatures leaves the propagator and memory kernel
unchanged but generally changes the predictive information.

Memory, predictive information, and irreversibility must therefore be
distinguished. At thermal equilibrium, or more generally on the
tuned-equilibrium manifold \(gT_\phi=hT\), the memory kernel and
\(\mathcal P_\phi(\tau)\) can be nonzero even though detailed balance
holds and entropy production vanishes. A hidden state may therefore
improve prediction without implying nonequilibrium dissipation.

Away from tuned equilibrium, both stable positive feedback
(\(0<gh<k_xk_\phi\)) and negative feedback (\(gh<0\)) can support
predictive information. In the positive-feedback regime, the
position-memory kernel is amplifying, \(K_x(t)<0\), whereas in the
negative-feedback regime it is restorative, \(K_x(t)>0\). This sign difference changes the propagator and the timescales over which the hidden state remains predictive, but does not by itself determine the amount of predictive information. As follows from Eq.~(\ref{eq:Gaussian_predictive_information}) and the short- and long-time limits of the propagator and noise covariance, for a stable, non-degenerate coupled system with \(g\neq0\), the predictive information vanishes both at zero and asymptotically long prediction lags, while being strictly positive at sufficiently short positive lags. It therefore reaches at least one maximum at a finite prediction time. The position and amplitude of this maximum depend on the coupling parameters and fluctuation statistics.
The variance-neutral line provides a particularly transparent
example of this distinction. For \(g\neq0\),
\(T_{\rm eff}=T\) implies \(C_{x\phi}=0\), and Gaussianity therefore
gives
\begin{equation}
    \mathcal{I}(x_t;\phi_t)=0.
\end{equation}
Nevertheless, Eq.~(\ref{eq:Gaussian_predictive_information}) yields
\(\mathcal P_\phi(\tau)>0\) whenever
\(G_{x\phi}(\tau)\neq0\). Thus, the hidden coordinate can be
independent of the present observable while still containing
information about its future. In this state, entropy production also
remains positive. Variance neutrality therefore provides a particularly clear example in which instantaneous statistical dependence, dynamical memory, and thermodynamic irreversibility are distinct properties.

\subsection{Predictive memory from the observed history}
\label{sec:observed_predictive_memory}

Can memory be detected without observing $\phi$~\cite{LapollaGodec2021}?
We ask whether an earlier observation of $x$ is required to predict its future once its present value is known.
For the unforced stationary process, we define the three-time diagnostic \emph{observed predictive memory}~\cite{Spinney2018}
at lag $\tau$ as the conditional mutual information
\begin{equation}
    \mathcal M(\tau)
    \equiv \mathcal{I}(x_{t-\tau};x_{t+\tau}\mid x_t).
\end{equation}
A positive value demonstrates predictive information
in the observed past beyond that contained in the
present state. In contrast, the ordinary two-time
mutual information can be nonzero even for a
Markovian process. For a first-order Markov process, past and future are conditionally
independent given the present. Hence, \(\mathcal M(\tau)>0\) provides a
direct signature, accessible from \(x\) alone, of the non-Markovian
memory generated by the hidden coordinate.

Because the process is Gaussian, this three-time
quantity is entirely determined by the stationary
autocorrelation. For Gaussian variables, the conditional
mutual information can be expressed in terms of the
partial correlation:
\[
    \mathcal{I}(X;Z|Y)
    =-\frac12\ln\left(1-\rho_{XZ|Y}^2\right),
\]
where $\rho_{XZ|Y}$ denotes the correlation coefficient
between the past and future conditioned on the present.
Writing $\rho_x(\tau)=C_{xx}(\tau)/C_{xx}(0)$,
Gaussian conditioning gives
\begin{equation}
    \mathcal M(\tau)
    =-\frac12\ln\!\left[1-r_{\rm c}^2(\tau)\right],
    \qquad
    r_{\rm c}(\tau)
    =\frac{\rho_x(2\tau)-\rho_x^2(\tau)}
           {1-\rho_x^2(\tau)}.
    \label{eq:observed_predictive_memory}
\end{equation}
For the uncoupled oscillator,
$\rho_x(\tau)=e^{-a_x\tau}$ and hence
$\mathcal M(\tau)=0$ at every lag.
Vanishing at a single lag, however, does not establish
Markovianity. As follows from Eq.~(\ref{eq:observed_predictive_memory}), for a stable process, \(\mathcal M(\tau)\) vanishes in both the short- and long-lag limits. Whenever the autocorrelation violates \(\rho_x(2\tau)=\rho_x^2(\tau)\) at an intermediate lag, the observed predictive memory is strictly positive and consequently reaches at least one maximum at a finite lag. Its magnitude therefore provides a quantitative measure of the departure from the Markov property at the selected time split.
Interestingly, the tuned-equilibrium regime also exhibits nonzero predictive memory, despite satisfying detailed balance and producing no entropy. This is consistent with Eq.~(\ref{eq:observed_predictive_memory}), which shows that nonzero predictive memory is associated with a violation of the Markovian consistency condition, rather than with thermodynamic irreversibility. In the present model, this non-Markovianity originates from the persistence of hidden dynamical degrees of freedom that influence the future evolution of the observable.

The variance-neutral state provides an instructive
contrast. Here $C_{x\phi}=0$, so that
$\rho_x(\tau)=G_{xx}(\tau)$ with $G(\tau)=e^{A\tau}$.
The propagator identity $G(2\tau)=G(\tau)^2$ then yields
\begin{equation}
    r_{\rm c}(\tau)
    =\frac{G_{x\phi}(\tau)G_{\phi x}(\tau)}
           {1-G_{xx}^2(\tau)}.
    \label{eq:neutral_predictive_memory}
\end{equation}
Thus, although the instantaneous mutual information
$\mathcal{I}(x_t;\phi_t)$ vanishes, the observed process retains
predictive memory whenever
$G_{x\phi}(\tau)G_{\phi x}(\tau)\neq0$.
Matching the uncoupled stationary variance therefore
does not restore its Markovian dynamics.

This measure requires only correlations of $x$ and
quantifies memory accessible at a specified observation
lag. It complements the hidden-state predictive
information above: one uses the observed past, the
other direct knowledge of the hidden present. We note that this diagnostic is closely related to tests based on
violations of the Chapman--Kolmogorov equation
\cite{LapollaGodec2021}.
For the stationary Gaussian process considered here,
both criteria reduce, at the time split $\tau+\tau$,
to testing whether
$\rho_x(2\tau)=\rho_x^2(\tau)$.
Their numerical measures differ, while $\mathcal M(\tau)$
directly quantifies the predictive information supplied
by the past beyond the present.

\subsection{Storage and readout of a past input}
\label{sec:information_recall}
We finally ask how much information about a past external
force is stored in the hidden variable and how much can
subsequently be recovered by observing $x$ after switch-off.
To quantify information about an external input,
an input ensemble must be specified.
We consider a Gaussian random force amplitude $F$
with zero mean and variance $V_F$, independent of
the bath noises.
The amplitude $F$ is drawn once for each realization
and remains constant until switch-off. Thus, $V_F$
describes the spread of input amplitudes across
preparations, or an observer's prior uncertainty,
rather than temporal fluctuations of the applied force.
Information about $F$ is encoded in the conditional
mean response, while thermal fluctuations limit its
readout. For a single known amplitude, the mutual
information vanishes because there is no input
uncertainty to resolve, although the mean response
remains nonzero in general.

Immediately before switch-off, the system has reached
the stationary state corresponding to the constant
force $F$. Its conditional mean therefore satisfies
the stationary force-balance equation
\begin{equation}
    A\langle\mathbf z_0\mid F\rangle
    +\begin{pmatrix}F/\gamma_x\\0\end{pmatrix}=0.
\end{equation}
Solving this equation gives
\begin{equation}
    \langle\mathbf z_0\mid F\rangle
    =\mathbf b_F F,
    \qquad
    \mathbf b_F
    =\frac{1}{k_xk_\phi-gh}
    \begin{pmatrix}
        k_\phi\\
        -h
    \end{pmatrix}.
    \label{eq:force_encoding_vector}
\end{equation}
The conditional covariance is the unforced stationary
covariance $\Sigma$, independent of $F$.
After switch-off,
\begin{equation}
    \langle\mathbf z_\tau\mid F\rangle
    =\mathbf r(\tau)F,
    \qquad
    \mathbf r(\tau)=e^{A\tau}\mathbf b_F,
\end{equation}
and the conditional covariance remains $\Sigma$.
Averaging over the input ensemble adds
$V_F\mathbf r(\tau)\mathbf r^\top(\tau)$ to the
covariance of the state.
The mutual information between the input amplitude
and a single observed coordinate can then be obtained
from the Gaussian-channel expression
\begin{equation}
    \mathcal I(F;Y)
    =\frac12\ln\left[
        1+\frac{\operatorname{Var}(\langle Y\mid F\rangle)}
        {\operatorname{Var}(Y\mid F)}
    \right].
\end{equation}
Applying this relation to a single coordinate gives

\begin{equation}
    \mathcal{I}(F;z_\alpha(\tau))
    =\frac12\ln\left[
        1+\frac{V_F r_\alpha^2(\tau)}
                 {\Sigma_{\alpha\alpha}}
    \right],
    \qquad \alpha=x,\phi.
    \label{eq:input_storage_readout}
\end{equation}
For the complete state, the corresponding information is
\begin{equation}
    \mathcal I(F;\mathbf z_\tau)
    =\frac12\ln\left[
        1+V_F\mathbf r^\top(\tau)
        \Sigma^{-1}\mathbf r(\tau)
    \right].
    \label{eq:joint_input_information}
\end{equation}
In particular, $\mathcal{I}(F;\phi_0)$ quantifies stored input
information, while $\mathcal{I}(F;x_\tau)$ quantifies its
readout through a later observation of $x$. Equivalently, the mutual information can be expressed
in terms of the reduction in uncertainty about the input
$\mathcal{I}(F;Y)=\frac12\ln[V_F/\operatorname{Var}(F\mid Y)]$, so these measures directly quantify reduction of
the uncertainty in estimating the applied force.

\begin{figure}
    \centering
    \includegraphics[width=1.0\linewidth]{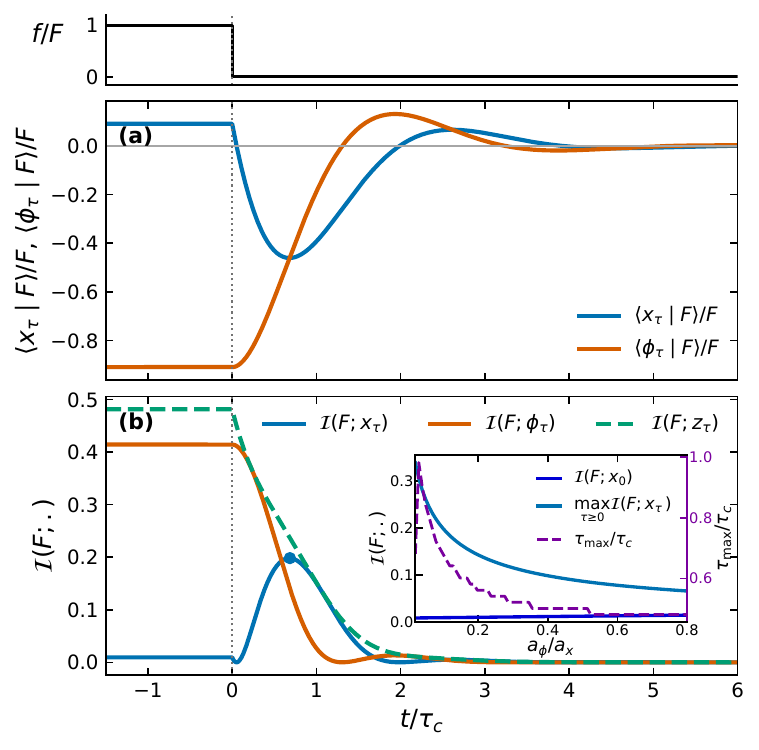}
    \caption{Storage and delayed readout of information about a past input. The external force \(f\) is switched off at \(t=0\), after being applied long enough to reach the stationary state. The vertical dotted line marks the switch-off time. (Top) Normalised forcing protocol \(f/F\). \textbf{(a)} Conditional mean responses of the two degrees of freedom, \(\langle x_t|F\rangle/F\) (blue) and \(\langle\phi_t|F\rangle/F\) (orange), following the removal of the force. \textbf{(b)} Time-dependent mutual information between the past input amplitude \(F\) and the system variables: \({\mathcal I}(F;x_t)\) (blue), \({\mathcal I}(F;\phi_t)\) (orange), and \({\mathcal I}(F;z_t)\) (green dashed). The blue marker indicates the maximum of \({\mathcal I}(F;x_t)\) after switch-off. The inset shows the information stored in the observed coordinate at switch-off, \({\mathcal I}(F;x_0)\) (dark blue), the maximum information subsequently recovered, \(\max_{\tau\geq0} {\mathcal I}(F;x_\tau)\) (blue), and the corresponding optimal readout time \(\tau_{\max}/\tau_c\) (purple dashed), when varying the inverse rate ratio \(1/\rho\). In the main plots, $k_\phi=0.1, g=-1$, $V_F=4$ and other parameters are set to unit. The quantity ($\tau_{\max}$) denotes the time after switch-off at which the information accessible through (x) reaches its maximum $\tau_{\max}=\underset{\tau\geq 0}{\operatorname{argmax}},\mathcal I(F;x_\tau).$}
    \label{fig:storage_readout}
\end{figure}

Figure~\ref{fig:storage_readout} illustrates delayed
readout for a small but finite $k_\phi$.
Before switch-off, adaptation strongly suppresses
the mean displacement of $x$.
After switch-off, the hidden displacement generates
a transient visible response, accompanied by a
maximum of $\mathcal I(F;x_\tau)$ at a finite delay.
The inset shows how the gain in accessible information
and the optimal readout time depend on the ratio of
the intrinsic relaxation rates. Further results on the oscillatory dynamics of information readout and its dependence on the coupling parameters are provided in Appendix \ref{app:oscillatory_readout} (Fig.\ref{fig:supp_storage_readout}).

The perfectly adapting case $k_\phi=0$, with finite
$gh<0$, is especially instructive:
\begin{equation}
    \begin{aligned}
        \mathbf b_F&=\begin{pmatrix}0\\1/g\end{pmatrix},
        \qquad \mathcal{I}(F;x_0)=0,\\
        \mathcal{I}(F;\phi_0)&=\frac12\ln\left[
            1+\frac{V_F}{g^2\Sigma_{\phi\phi}}\right].
    \end{aligned}
    \label{eq:perfect_adaptation_storage}
\end{equation}
The adapted observable contains no stationary
information about the force amplitude, while the
hidden coordinate retains it.
After switch-off,
\begin{equation}
    \mathcal{I}(F;x_\tau)
    =\frac12\ln\left[
        1+\frac{V_FG_{x\phi}^2(\tau)}
                 {g^2\Sigma_{ xx}}
    \right].
    \label{eq:perfect_adaptation_readout}
\end{equation}
The relaxation of $x$ thus reveals information that
was hidden in the adapted state.

More generally, the Markov property after switch-off
implies the conditional data-processing bound
\begin{equation}
    \mathcal{I}(F;x_\tau\mid x_0)
    \leq \mathcal{I}(F;\phi_0\mid x_0).
    \label{eq:recall_information_bound}
\end{equation}

Thus, once $x_0$ is known, a later observation cannot
reveal more additional information about the input
than was available in the initial hidden coordinate.
The duration of readout is controlled by the coupled
propagator and background fluctuations, rather than
by the bare memory time $\tau_m$ alone. In particular,
at $k_\phi=0$ this bare time formally diverges, but
stable coupled relaxation still erases the
input-dependent displacement and its information.
These expressions describe individual observations;
a time record of $x$ can contain additional information.

\section{Conclusion}

This work has used a minimal linear stochastic model to connect
feedback, adaptive response, memory, and information within a
common analytical description. Building on earlier studies~\cite{PhysRevE.87.062130, PhysRevE.85.061127,WangTang2016,Loos_2020,pareto},
we have emphasized the distinctions between response adaptation
and fluctuation suppression, memory kernels and information
storage, and visible-bath entropy flow and total entropy production. These
distinctions help clarify how the same hidden dynamics can
manifest differently in response, correlations, dissipation,
and information readout.

Several questions extend naturally beyond this setting. How
do additional hidden variables of the memory-bearing environment or nonlinear feedback modify
the relation between adaptive response and information retention?
Which thermodynamic properties remain identifiable when the
hidden dynamics are not known in advance? These questions connect
to ongoing work on hidden active degrees of
freedom~\cite{PhysRevResearch.6.013190}, information
transduction~\cite{PhysRevLett.133.158401}, and
adaptation--dissipation trade-offs~\cite{pareto}.The present model supplies an explicit reference point for investigating these questions in more complex systems.

Controlled preparation and readout protocols also offer a route to relating stored information to useful work, as explored in experiments on environmental memory~\cite{muruga2026extractingworkhiddendegrees}. Natural extensions of the present model include its generalization to one-dimensional chains, where feedback gives rise to antiresonances and tunable adaptive mechanical filtering~\cite{johannes}, and the investigation of relaxation protocols such as the Kovacs effect, which connects the sign of the feedback to normal and anomalous relaxation responses~\cite{andre}. 

\section*{Acknowledgments}

We thank Nils G\"oth for useful discussions, Johannes Steppe for a critical reading of the manuscript, Sarah Loos and Aljaz Godec for useful comments.  J.D. acknowledges funding by the Deutsche Forschungsgemeinschaft (DFG) via the Research Unit FOR 5099 “Reducing complexity of nonequilibrium systems” (Project No. 431945604).

\appendix
\section{Detailed balance and fluctuation--dissipation
relations}
\label{app:App_Detailed}

We consider the stable stationary system with positive
bath temperatures and no external driving. Both $x$
and $\phi$ are even under time reversal.
For the drift matrix $A$ introduced in Sec.~III,
the diffusion matrix is
\begin{equation}
    D=k_B
    \begin{pmatrix}
        T/\gamma_x & 0\\
        0 & T_\phi/\gamma_\phi
    \end{pmatrix}.
\end{equation}
For this Ornstein--Uhlenbeck process, detailed balance
is equivalent to vanishing stationary probability
current and requires~\cite{VanKampen1992,Loos_2020}
\begin{equation}
    AD=DA^\top
    \quad\Longleftrightarrow\quad
    gT_\phi=hT.
    \label{eq:tuned_condition}
\end{equation}
This is the tuned-equilibrium (TE) condition.
It also implies zero total stationary entropy
production. A constant external force shifts the
stationary mean without changing this condition.

To state the response relations, let $\chi_{ij}(\omega)$
denote the susceptibility of coordinate $i$ to an
additive force in the Langevin equation for coordinate
$j$. With the Fourier convention
$x(\omega)=\int_{-\infty}^{\infty}x(t)e^{-i\omega t}\,dt$,
define the stationary spectra by
\begin{equation}
    S_{ij}(\omega)
    =\int_{-\infty}^{\infty}
    \langle\delta z_i(t)\delta z_j(0)\rangle_{\rm s}
    e^{-i\omega t}\,dt.
\end{equation}
Under the TE condition, the fluctuation--dissipation
relations take the form
\begin{equation}
    S_{ij}(\omega)
    =-\frac{2k_BT_j}{\omega}
    \operatorname{Im}\chi_{ij}(\omega),
    \qquad i,j\in\{x,\phi\},
    \label{eq:FDT1_general}
\end{equation}
where $T_x=T$. In particular, each diagonal response
satisfies the scalar FDT at its own bath temperature.

The cross responses illustrate the associated
temperature-weighted Onsager symmetry. Writing
\begin{equation}
    \mathcal D(\omega)
    =(k_x+i\omega\gamma_x)
     (k_\phi+i\omega\gamma_\phi)-gh,
\end{equation}
we have
\begin{equation}
    \chi_{x\phi}(\omega)=-\frac{g}{\mathcal D(\omega)},
    \qquad
    \chi_{\phi x}(\omega)=-\frac{h}{\mathcal D(\omega)}.
\end{equation}
Consequently, the TE condition implies
\begin{equation}
    T_\phi\chi_{x\phi}(\omega)
    =T\chi_{\phi x}(\omega).
    \label{eq:Onsager_weighted}
\end{equation}
At equal bath temperatures this reduces to ordinary
response symmetry, $\chi_{x\phi}=\chi_{\phi x}$,
with reciprocal coupling $g=h$.
At unequal temperatures, detailed balance instead
requires the weighted symmetry above.

\section{Stationary covariances and distributions}
\label{app:Covariances}

We consider the stable, unforced system.
Using the drift matrix $A$ introduced in Sec.~III
and the diffusion matrix $D$ given in
App.~\ref{app:App_Detailed}, the stationary covariance
matrix
\begin{equation}
    \Sigma=
    \begin{pmatrix}
        C_{xx} & C_{x\phi}\\
        C_{x\phi} & C_{\phi\phi}
    \end{pmatrix}
\end{equation}
satisfies the Lyapunov equation
\begin{equation}
    A\Sigma+\Sigma A^\top+2D=0.
    \label{eq:lyapunov_B}
\end{equation}
For $k_\phi>0$, its diagonal components give
\begin{align}
    C_{xx}
    &=\frac{k_BT}{k_x}
      -\frac{g}{k_x}C_{x\phi},
    \label{eq:cxx_sub_B}\\
    C_{\phi\phi}
    &=\frac{k_BT_\phi}{k_\phi}
      -\frac{h}{k_\phi}C_{x\phi}.
    \label{eq:cphiphi_sub_B}
\end{align}
Substitution into the off-diagonal component yields
\begin{equation}
    C_{x\phi}
    =-\frac{\Delta_{\rm ad}}
    {k_\phi k_{\rm eff}
    (k_x\gamma_\phi+k_\phi\gamma_x)},
    \label{eq:cxphi_final_B}
\end{equation}
where $k_{\rm eff}$ and $\Delta_{\rm ad}$ are defined
in Eqs.~(\ref{eq:keff}) and (\ref{eq:Teff}).
Equations~(\ref{eq:cxx_sub_B})--(\ref{eq:cxphi_final_B})
specify all stationary covariances and directly yield
the effective temperature in Eq.~(\ref{eq:Teff}).

For $k_\phi=0$ and $gh<0$, the coupled dynamics remains
stable, but the expressions containing $1/k_\phi$ must not
be evaluated term by term. Directly solving
Eq.~(\ref{eq:lyapunov_B}) gives the finite covariances
\begin{equation}
    \begin{aligned}
        C_{x\phi}&=\frac{k_BT_\phi}{h},\\
        C_{xx}&=\frac{k_B}{k_x}\left(T-\frac{g}{h}T_\phi\right),\\
        C_{\phi\phi}&=-\frac{k_x}{g}C_{x\phi}
        -\frac{h\gamma_x}{g\gamma_\phi}C_{xx}.
    \end{aligned}
    \label{eq:covariances_perfect_adaptation}
\end{equation}
These covariances apply to the perfectly adapting protocol
in Sec.~\ref{sec:information_recall}.

The stationary distribution is
\begin{equation}
    P_{\rm s}(x,\phi)
    =\frac{1}{2\pi\sqrt{\det\Sigma}}
    \exp\left[
        -\frac12\mathbf z^\top\Sigma^{-1}\mathbf z
    \right],
    \qquad \mathbf z=(x,\phi)^\top.
    \label{eq:Ps_general_B}
\end{equation}
A constant external force shifts the mean without
changing $\Sigma$; in that case, $\mathbf z$ in the
exponent is replaced by
$\mathbf z-\langle\mathbf z\rangle_{\rm s}$.

On the variance-neutral line $\Delta_{\rm ad}=0$,
the cross-covariance vanishes and both diagonal
covariances equal their uncoupled values.
Consequently,
\begin{equation}
    P_{\rm s}(x,\phi)
    =P_x^{(0)}(x)P_\phi^{(0)}(\phi),
\end{equation}
where $P_\alpha^{(0)}$ are the uncoupled Gaussian
distributions at the respective bath temperatures.
For nonzero coupling and positive temperatures,
this condition requires $gh<0$ and therefore breaks
detailed balance. Equal-time statistical independence
thus coexists with coupled, irreversible dynamics.

Under the distinct tuned-equilibrium condition
$gT_\phi=hT$, the stationary current vanishes and
\begin{equation}
    \Sigma_{ \rm TE}^{-1}
    =-D^{-1}A
    =\frac{1}{k_B}
    \begin{pmatrix}
        k_x/T & g/T\\
        h/T_\phi & k_\phi/T_\phi
    \end{pmatrix}.
    \label{eq:Sigma_TE_inverse_B}
\end{equation}
This matrix is symmetric precisely because
$g/T=h/T_\phi$.
For equal temperatures and reciprocal coupling,
the distribution reduces to
$P_{\rm s}\propto\exp[-H/(k_BT)]$, with
\begin{equation}
    H(x,\phi)
    =\frac12 k_xx^2+\frac12 k_\phi\phi^2+gx\phi.
\end{equation}
The stability condition $k_xk_\phi>g^2$ ensures
that this quadratic potential is positive definite.

\section{Entropy balance and dissipation formulas}
\label{app:App_EP}
\label{app:App_calculations}

\subsection*{Entropy balance and stationary heat currents}

Write $\mathbf z=(x,\phi)^\top$ and
$\mathbf F=(-k_xx-g\phi+f_{\rm ext},
            -k_\phi\phi-hx)^\top$.
The probability current is
\begin{equation}
    \mathbf J
    =(A\mathbf z+\mathbf b)P-D\nabla P,
    \qquad
    \mathbf b(t)=
    \begin{pmatrix}
        f_{\rm ext}(t)/\gamma_x\\
        0
    \end{pmatrix},
    \label{eq:probability_current}
\end{equation}
where $A$ and $D$ are the drift and diffusion matrices.
Thus, additive forcing changes $\mathbf b$, while
$A$ remains fixed.

With heat positive into the reservoirs, stochastic
energetics gives~\cite{sekimoto_stochastic_2010}
\begin{equation}
    \langle\dot Q_\alpha\rangle
    =\langle F_\alpha\circ\dot z_\alpha\rangle
    =\int F_\alpha J_\alpha\,{\rm d}\mathbf z,
    \qquad \alpha=x,\phi,
    \label{eq:heat_current_appendix}
\end{equation}
where $\circ$ denotes the Stratonovich convention.
Using the Fokker--Planck equation and integrating by
parts, with vanishing boundary terms, yields
\begin{equation}
    \frac{{\rm d}S_{\rm sys}}{{\rm d}t}
    =\dot S_{\rm tot}
     -\sum_{\alpha=x,\phi}
      \frac{\langle\dot Q_\alpha\rangle}{T_\alpha},
    \label{eq:entropy_balance_appendix}
\end{equation}
where $T_x=T$,
$S_{\rm sys}=-k_B\int P\ln P\,{\rm d}\mathbf z$, and
\begin{equation}
    \dot S_{\rm tot}
    =k_B\int
    \frac{\mathbf J^\top D^{-1}\mathbf J}{P}
    \,{\rm d}\mathbf z
    \geq0.
    \label{eq:current_entropy_production}
\end{equation}
This is the standard entropy balance for overdamped
diffusion with independent thermal baths
\cite{Seifert2012}.

In the unforced stationary state,
$\langle x\circ\dot x\rangle
=\langle\phi\circ\dot\phi\rangle=0$ and
$\langle x\dot\phi\rangle=-\langle\phi\dot x\rangle$.
Equation~(\ref{eq:heat_current_appendix}) therefore
gives Eq.~(\ref{eq:QxQphi}).
Evaluating the cross-correlation with the stationary
covariances gives Eq.~(\ref{eq:phixdot_cov}) and hence
the housekeeping rate Eq.~(\ref{eq:S_tot_expression}).
% \cmt{\subsection*{Power Spectral Density}

% % The power spectral density (PSD) of a stochastic process, in our case the effective noise $\xi_{\rm eff}$, is defined as Fourrier transform of the averaged time-correlation $\langle \xi_{\rm eff}(0)\xi_{\rm eff}(t)\rangle$. The negative plane $t<0$ of the function is defined by the time-reversal symmetry $\langle \xi_{\rm eff}(0)\xi_{\rm eff}(t)\rangle = \langle \xi_{\rm eff}(0)\xi_{\rm eff}(-t)\rangle$ (Importantly, this would not follow from direct computation of the time-correlation of Eq.~\ref{eq:effnoise}). Consequently, only the real part of the PSD is relevant. Importantly, the PSD satisfies the relation
% \begin{align*}
%     S_{\xi_{\rm eff}\xi_{\rm eff}}(\omega) =& \underset{T\rightarrow\infty}{\lim} \frac{\langle \vert \xi_{\rm eff,T}(\omega)\vert^2\rangle}{T} \\
%     \text{with } \xi_{\rm eff,T}(\omega) :=& \int_{-T/2}^{T/2} e^{-i\omega t} \langle \xi_{\rm eff}(t) \rangle\,dt\,,
% \end{align*}
% such that Eq.~\ref{eq:spectrum_response_noise} is fulfilled.
\subsection*{Spectral evaluation of visible-bath dissipation}

The Harada--Sasa expression
Eq.~(\ref{eq:harada_sasa}) follows from the
bath-force representation
$\langle\dot Q_x\rangle
=\langle(\gamma_x\dot x-\xi_x)\circ\dot x\rangle$
and the response to the additive noise $\xi_x$
\cite{Harada2005}.
For overdamped white-noise dynamics, the two terms
are individually singular; their difference is
evaluated with a common regularization, or directly
as the combined spectral integrand.

Using
$\chi_{xx}=(k_\phi+i\omega\gamma_\phi)/
\mathcal D(\omega)$, the fluctuation--response
difference becomes
\begin{equation}
    \omega^2S_{xx}(\omega)
    +2k_BT\omega\operatorname{Im}\chi_{xx}(\omega)
    =
    \frac{
        2k_B\gamma_\phi g(gT_\phi-hT)\omega^2
    }{|\mathcal D(\omega)|^2}.
    \label{eq:HS_integrand_appendix}
\end{equation}
For stable parameters,
\begin{equation}
    \int_{-\infty}^{\infty}
    \frac{{\rm d}\omega}{2\pi}
    \frac{\omega^2}{|\mathcal D(\omega)|^2}
    =
    \frac{1}{
        2\gamma_x\gamma_\phi
        (k_x\gamma_\phi+k_\phi\gamma_x)
    }.
    \label{eq:spectral_integral_appendix}
\end{equation}
Inserting this identity into the Harada-Sasa
relation yields Eq.~(\ref{eq:S_app_explicit}),
in agreement with the direct stationary heat current.
Thus, the force-based and spectral calculations
measure the same visible-bath entropy flow .

\subsection*{Exact decomposition under deterministic driving}

The external force enters the dynamics through the drift vector
\begin{equation}
    \mathbf b(t)=
    \begin{pmatrix}
        f_{\rm ext}(t)/\gamma_x\\
        0
    \end{pmatrix}.
\end{equation}
Let $\mathbf m(t)=\langle\mathbf z(t)\rangle$,
$\mathbf y=\mathbf z-\mathbf m(t)$, and
$C(t)=\langle\mathbf y\mathbf y^\top\rangle$.
The mean and centered covariance obey
\begin{equation}
    \dot{\mathbf m}=A\mathbf m+\mathbf b(t),
    \qquad
    \dot C=AC+CA^\top+2D.
    \label{eq:mean_covariance_driving}
\end{equation}
The covariance dynamics is independent of the
additive force. For a Gaussian state with \(C(t)=\Sigma\), the distribution is a translated
stationary Gaussian, and
\begin{equation}
    P(\mathbf z,t)=P_{\rm s}(\mathbf y),
    \qquad
    \frac{\mathbf J}{P}
    =\dot{\mathbf m}
     +(A+D\Sigma^{-1})\mathbf y.
    \label{eq:translated_current}
\end{equation}
Substituting into
Eq.~(\ref{eq:current_entropy_production}),
the cross term vanishes because
$\langle\mathbf y\rangle=0$, giving
\begin{equation}
    \dot S_{\rm tot}
    =\dot S_{\rm hk}
    +k_B\dot{\mathbf m}^{\top}D^{-1}\dot{\mathbf m}.
    \label{eq:driven_EP_appendix}
\end{equation}
Since $k_BD^{-1}=\operatorname{diag}
(\gamma_x/T,\gamma_\phi/T_\phi)$,
this yields Eq.~(\ref{eq:EP_decomposition}).
The same separation holds bath by bath.
Writing the deterministic mean force as
$\overline F_\alpha=\gamma_\alpha\dot m_\alpha$
and averaging the centered fluctuations gives
\begin{equation}
    \langle\dot Q_\alpha(t)\rangle
    =\langle\dot Q_\alpha\rangle_{\rm hk}
     +\gamma_\alpha\dot m_\alpha^2.
    \label{eq:driven_heat_appendix}
\end{equation}
The translated distribution has constant Shannon
entropy, so the total entropy production equals the
sum of the reservoir entropy flows even while the
means vary. 

The translated distribution has constant Shannon entropy,
so the total entropy production equals the sum of the
reservoir entropy flows. Substituting the harmonic mean
responses into Eq.~(\ref{eq:driven_heat_appendix}) and averaging over one period
gives Eq.~(\ref{eq:S_ex_harmonic_final}). Evaluating
$\overline{f_{\rm ext}\dot m_x}$ gives Eq.~(\ref{eq:injected_power}).
Multiplying the mean equations by their respective
velocities, dividing by the bath temperatures, and
averaging over a period yields Eq.~(\ref{eq:driven_energy_balance}).

%\subsection*{\cmt{Excess entropy production under external driving}}

\section{Damped oscillatory readout dynamics}
\label{app:oscillatory_readout}

The dynamics shown in Fig.~\ref{fig:storage_readout} correspond
to a regime of damped oscillatory relaxation. In this regime, the conditional mean responses exhibit oscillations following the switch-off of the external force. The information dynamics inherit this oscillatory behaviour:
in particular, $\mathcal I(F;x_\tau)$ displays a delayed maximum
before progressively decaying.

\begin{figure}
    \centering
    \includegraphics[width=\linewidth]
    {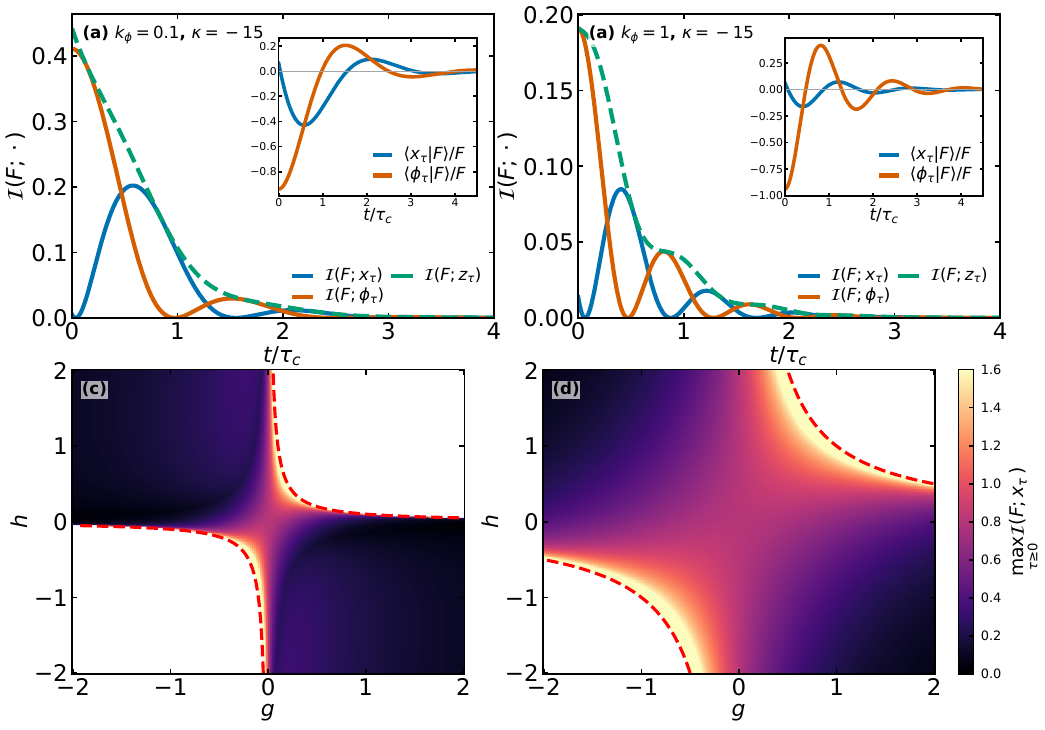}
    \caption{
    Storage and delayed readout for different values of the
    hidden restoring coefficient.
    (a,b) Time-dependent mutual informations
    $\mathcal I(F;x_\tau)$ (blue),
    $\mathcal I(F;\phi_\tau)$ (orange), and
    $\mathcal I(F;\mathbf z_\tau)$ (green), for $\kappa=-15$, $k_\phi=0.1$ and $k_\phi=1$, respectively. The insets show the corresponding conditional mean responses
    $\langle x_\tau|F\rangle/F$ and
    $\langle\phi_\tau|F\rangle/F$.
    (c,d) Maximum readout information
    $\max_{\tau\geq0}\mathcal I(F;x_\tau)$ in the $(g,h)$
    plane, for $k_\phi=0.1$ and $k_\phi=1$, respectively.
    The dashed red curve indicates the stability boundary
    $gh=k_xk_\phi$. The white regions correspond to unstable
    parameter values.
    In all panels, $V_F=4$ and the remaining parameters are
    set to unity.}
    \label{fig:supp_storage_readout}
\end{figure}

To further illustrate this behaviour, Fig.~\ref{fig:supp_storage_readout}
shows the dynamics for a stronger coupling, $\kappa=-15$, compared
with $\kappa=-10$ in the main figure. This choice enhances the
oscillatory character of the relaxation. The upper panels compare
two values of the hidden-variable restoring coefficient,
$k_\phi=0.1$ and $k_\phi=1$, showing the corresponding
time-dependent information measures and conditional mean
responses in the insets. The lower panels show the maximum
information accessible through the observed coordinate,
$\max_{\tau\geq0}\mathcal I(F;x_\tau)$, in the $(g,h)$ parameter
plane for the two values of $k_\phi$. These maps provide a
complementary view of how the readout depends on the coupling
strengths and on the hidden-variable restoring coefficient.

\bibliography{refs}

\end{document}